\pdfoutput=1
\documentclass{article}

\usepackage{PRIMEarxiv}

\usepackage[utf8]{inputenc}
\usepackage[T1]{fontenc}
\usepackage{amssymb}
\usepackage{amsmath}
\usepackage{booktabs}
\usepackage{array}
\usepackage{tabularx}
\usepackage{placeins}
\usepackage{microtype}
\usepackage{graphicx}
\usepackage{fancyhdr}
\usepackage{xspace}
\xspaceaddexceptions{\%}
\usepackage[round]{natbib}
\usepackage{xurl}
\usepackage{hyperref}
\hypersetup{colorlinks=true, linkcolor=blue, citecolor=blue, urlcolor=blue}
\hypersetup{pdftitle={Beat It, Then Like It: What Online Ratings Tell Users Who Might Fail},
  pdfauthor={Zihan Chen, Zhaoqi Cheng, Kaige Gao},
  pdfkeywords={Online ratings, Online reviews, Self-selection bias, Electronic word of mouth, Expectation disconfirmation, Rating aggregation, Recommender systems, User-generated content, Video games}}

\newcommand{\tablesize}{\fontsize{8}{10}\selectfont\setlength{\tabcolsep}{3.5pt}}

\newtheorem{proposition}{Proposition}

\newcommand{\NLevelsAll}{26.6~million\xspace}
\newcommand{\FirstUpload}{27 June 2019\xspace}
\newcommand{\LastUpload}{12 February 2022\xspace}
\newcommand{\NCommentsAll}{31.9~million\xspace}
\newcommand{\NPlayersAll}{5.6~million\xspace}
\newcommand{\ShareLevelsComplete}{99.7\xspace}
\newcommand{\SharePlaysComplete}{73\xspace}
\newcommand{\MinPlayers}{20\xspace}
\newcommand{\CutOne}{3.1\xspace}
\newcommand{\CutNine}{77.3\xspace}
\newcommand{\NLevelsBase}{13.7~million\xspace}
\newcommand{\LikeListExact}{90\xspace}
\newcommand{\LikeListCorr}{0.987\xspace}
\newcommand{\ClearListCorr}{0.984\xspace}
\newcommand{\PlayListCorr}{0.965\xspace}
\newcommand{\ClearListMedian}{0.95\xspace}
\newcommand{\PlayListMedian}{0.95\xspace}
\newcommand{\LikeExactHard}{99\xspace}
\newcommand{\LikeExactMin}{86\xspace}
\newcommand{\ClearMedHard}{1.00\xspace}
\newcommand{\ClearMedEasy}{0.91\xspace}
\newcommand{\LabelEasyCR}{61\xspace}
\newcommand{\LabelNormalCR}{22\xspace}
\newcommand{\LabelExpertCR}{5.6\xspace}
\newcommand{\LabelSuperCR}{0.9\xspace}
\newcommand{\NEdge}{52\xspace}
\newcommand{\NPlays}{290.3~million\xspace}
\newcommand{\NPlayers}{4.84~million\xspace}
\newcommand{\NLevels}{4.31~million\xspace}
\newcommand{\NComments}{27.5~million\xspace}
\newcommand{\NCommenters}{2.29~million\xspace}
\newcommand{\NCommentLevels}{7.37~million\xspace}
\newcommand{\ShareStamp}{48\xspace}
\newcommand{\NonFinLikeShare}{15\xspace}
\newcommand{\ClearAll}{64\xspace}
\newcommand{\LikeAll}{11.9\xspace}
\newcommand{\LikeClearAll}{15.9\xspace}
\newcommand{\LikeFailAll}{5.0\xspace}
\newcommand{\LikeFailMin}{4.0\xspace}
\newcommand{\LikeFailMax}{6.9\xspace}
\newcommand{\ClearEasy}{95\xspace}
\newcommand{\ClearHard}{11\xspace}
\newcommand{\LikeClearEasy}{12.4\xspace}
\newcommand{\LikeClearHard}{52.3\xspace}
\newcommand{\LikeFailHard}{5.8\xspace}
\newcommand{\LikeFailEasy}{11.3\xspace}
\newcommand{\RatioHardEasy}{4.2\xspace}
\newcommand{\ClearVigOne}{6\xspace}
\newcommand{\LikeClearVigOne}{67\xspace}
\newcommand{\GapHard}{46.5\xspace}
\newcommand{\GapEasy}{1.1\xspace}
\newcommand{\LikeHard}{10.7\xspace}
\newcommand{\LikeMax}{13.1\xspace}
\newcommand{\NFEPlays}{72.4~million\xspace}
\newcommand{\NFEPlayers}{1.21~million\xspace}
\newcommand{\FEPooled}{15.8\xspace}
\newcommand{\FEPooledSE}{0.08\xspace}
\newcommand{\FEHard}{39.6\xspace}
\newcommand{\FEEasy}{4.7\xspace}
\newcommand{\NWithinPlayers}{0.69~million\xspace}
\newcommand{\WithinHardClear}{40.3\xspace}
\newcommand{\WithinEasyClear}{12.3\xspace}
\newcommand{\WithinHardFail}{6.2\xspace}
\newcommand{\WithinEasyFail}{10.0\xspace}
\newcommand{\WithinHighHard}{40.1\xspace}
\newcommand{\WithinHighEasy}{9.9\xspace}
\newcommand{\WithinLowHard}{41.3\xspace}
\newcommand{\WithinLowEasy}{14.8\xspace}
\newcommand{\LifeHard}{11\xspace}
\newcommand{\LifeEasy}{23\xspace}
\newcommand{\CorrAbilityLife}{0.09\xspace}
\newcommand{\SbarShare}{65\xspace}
\newcommand{\PRRawHard}{38th\xspace}
\newcommand{\PRCfHard}{78th\xspace}
\newcommand{\TopOneHardRaw}{18\xspace}
\newcommand{\TopOneHardCf}{93\xspace}
\newcommand{\FinTopCf}{27\xspace}
\newcommand{\PriorKA}{13\xspace}
\newcommand{\PriorMuA}{15.7\xspace}
\newcommand{\SplitFinLikeCf}{49\xspace}
\newcommand{\SplitFinLikeRaw}{27\xspace}
\newcommand{\UnshrunkFinTop}{1\xspace}
\newcommand{\AggShrunkPR}{16th\xspace}
\newcommand{\OffLikeHard}{7.5\xspace}
\newcommand{\OffLikeMax}{10.2\xspace}
\newcommand{\OffBooHard}{5.3\xspace}
\newcommand{\OffBooEasy}{3.3\xspace}
\newcommand{\ShareFinLikesHard}{5.3\xspace}
\newcommand{\SharePlaysHard}{9.8\xspace}
\newcommand{\SplitLikeCf}{19.9\xspace}
\newcommand{\SplitLikeRaw}{20.9\xspace}
\newcommand{\VerLevels}{2.62~million\xspace}
\newcommand{\VerShare}{61\xspace}
\newcommand{\VerPlays}{55\xspace}
\newcommand{\VerHardClear}{51.7\xspace}
\newcommand{\VerHardFail}{5.7\xspace}
\newcommand{\VerEasyClear}{10.8\xspace}
\newcommand{\VerEasyFail}{9.3\xspace}
\newcommand{\NClockComments}{31.9~million\xspace}
\newcommand{\IntervalCutA}{1.1\xspace}
\newcommand{\IntervalCutB}{2.1\xspace}
\newcommand{\IntervalCutC}{5.0\xspace}
\newcommand{\LtOneRevN}{3,003\xspace}
\newcommand{\LtOneRevPraiseAbs}{8.8\xspace}
\newcommand{\LtOneRevComplaint}{4.8\xspace}
\newcommand{\LtOneFwdN}{16,257\xspace}
\newcommand{\LtOneFwdPraise}{16.5\xspace}
\newcommand{\LtOneFwdComplaintAbs}{4.9\xspace}
\newcommand{\NThreadsBoth}{441,103\xspace}
\newcommand{\ShareForward}{79\xspace}
\newcommand{\ShareReverse}{21\xspace}
\newcommand{\NMixed}{329\xspace}
\newcommand{\FlagValBeaten}{97.3\xspace}
\newcommand{\FlagValUnbeaten}{37.1\xspace}
\newcommand{\FlagValReverse}{99.2\xspace}
\newcommand{\FlagValForward}{98.5\xspace}
\newcommand{\NPairsBA}{79,563\xspace}
\newcommand{\NPairsBB}{299,566\xspace}
\newcommand{\NPairsAA}{425,173\xspace}
\newcommand{\NPairsRev}{13,156\xspace}
\newcommand{\PraiseBefore}{28.1\xspace}
\newcommand{\PraiseAfter}{45.2\xspace}
\newcommand{\ComplaintBefore}{15.7\xspace}
\newcommand{\ComplaintAfter}{4.5\xspace}
\newcommand{\RevPraiseFirst}{47.4\xspace}
\newcommand{\RevPraiseSecond}{32.9\xspace}
\newcommand{\RevComplaintFirst}{4.0\xspace}
\newcommand{\RevComplaintSecond}{12.5\xspace}
\newcommand{\PraiseBB}{$-$1.0\xspace}
\newcommand{\ComplaintBB}{$-$0.8\xspace}
\newcommand{\PraiseAA}{0.0\xspace}
\newcommand{\ComplaintAA}{$-$0.4\xspace}
\newcommand{\DidPraise}{18.1\xspace}
\newcommand{\DidPraiseSE}{0.63\xspace}
\newcommand{\DidComplaintAbs}{10.4\xspace}
\newcommand{\DidComplaintSE}{0.40\xspace}
\newcommand{\DidRevPraiseAbs}{14.4\xspace}
\newcommand{\DidRevPraiseSE}{0.70\xspace}
\newcommand{\DidRevComplaint}{8.9\xspace}
\newcommand{\DidRevComplaintSE}{0.32\xspace}
\newcommand{\RwPraise}{+22.1\xspace}
\newcommand{\RwComplaint}{$-$12.7\xspace}
\newcommand{\RwRevPraise}{$-$14.0\xspace}
\newcommand{\RwRevComplaint}{+9.1\xspace}
\newcommand{\TrCompPraiseBA}{32\xspace}
\newcommand{\TrCompCompBA}{13\xspace}
\newcommand{\TrCompPraiseBB}{7\xspace}
\newcommand{\TrCompCompBB}{37\xspace}
\newcommand{\TrPraisePraiseRev}{49\xspace}
\newcommand{\TrPraisePraiseAA}{66\xspace}
\newcommand{\StampSeriouslyBefore}{15.7\xspace}
\newcommand{\StampToughBefore}{14.1\xspace}
\newcommand{\StampBeatAfter}{21.2\xspace}
\newcommand{\StampGoodAfter}{13.5\xspace}
\newcommand{\StampSeriouslyAfter}{4.5\xspace}
\newcommand{\FacePosBefore}{21.9\xspace}
\newcommand{\FacePosAfter}{31.7\xspace}
\newcommand{\FaceNegBefore}{12.7\xspace}
\newcommand{\FaceNegAfter}{5.5\xspace}
\newcommand{\FacePosRevFirst}{39.2\xspace}
\newcommand{\FacePosRevSecond}{31.0\xspace}
\newcommand{\FaceNegRevFirst}{4.5\xspace}
\newcommand{\FaceNegRevSecond}{7.3\xspace}
\newcommand{\NLinked}{702,658\xspace}
\newcommand{\SelPraiseBeat}{29.7\xspace}
\newcommand{\SelPraiseNever}{16.2\xspace}
\newcommand{\SelComplaintBeat}{16.5\xspace}
\newcommand{\SelComplaintNever}{23.7\xspace}
\newcommand{\LPMCleared}{21.8\xspace}
\newcommand{\LPMClearedSE}{0.29\xspace}
\newcommand{\LikeComplaintBeat}{35.6\xspace}
\newcommand{\LikeComplaintNever}{16.6\xspace}
\newcommand{\LikePraiseBeat}{68.2\xspace}
\newcommand{\LikePraiseNever}{67.0\xspace}
\newcommand{\LikeByPraise}{68\xspace}
\newcommand{\LikeByComplaint}{21\xspace}
\newcommand{\DoseCompBeforeHard}{18.8\xspace}
\newcommand{\DoseCompBeforeEasy}{9.3\xspace}
\newcommand{\DosePraiseBeforeHard}{17.0\xspace}
\newcommand{\DosePraiseBeforeEasy}{42.4\xspace}
\newcommand{\DoseCompAfterMin}{3.9\xspace}
\newcommand{\DoseCompAfterMax}{4.9\xspace}
\newcommand{\DosePraiseAfterMin}{34\xspace}
\newcommand{\DosePraiseAfterMax}{52\xspace}
\newcommand{\IntervalMedianMin}{2\xspace}
\newcommand{\IntervalRevMedianMin}{33\xspace}
\newcommand{\DoseCompChangeHardAbs}{14.9\xspace}
\newcommand{\DoseCompChangeEasyAbs}{5.3\xspace}
\newcommand{\DosePraiseChangeEasy}{9.1\xspace}
\newcommand{\DosePraiseChangeRestMin}{16.0\xspace}
\newcommand{\DosePraiseChangeRestMax}{23.2\xspace}
\newcommand{\NTestPlays}{29.0~million\xspace}
\newcommand{\NTestPlayers}{484,046\xspace}
\newcommand{\NTrainPlays}{261.4~million\xspace}
\newcommand{\NEvalPlays}{7.3~million\xspace}
\newcommand{\NEvalPlayers}{223,060\xspace}
\newcommand{\PClearAUC}{0.884\xspace}
\newcommand{\SClearAUC}{0.839\xspace}
\newcommand{\NCFPlayers}{1.45~million\xspace}
\newcommand{\NCFPlays}{86.8~million\xspace}
\newcommand{\SThreePriorKA}{13.7\xspace}
\newcommand{\SThreePriorMuA}{15.7\xspace}
\newcommand{\SThreePriorKB}{123\xspace}
\newcommand{\SThreePriorMuB}{5.0\xspace}
\newcommand{\SThreePriorKS}{1.9\xspace}
\newcommand{\GBIterBase}{223\xspace}
\newcommand{\GBIterFull}{172\xspace}
\newcommand{\BlendKappa}{5\xspace}
\newcommand{\NWithinPlayersThree}{113,077\xspace}
\newcommand{\AUCAvg}{0.568\xspace}
\newcommand{\WAUCAvg}{0.554\xspace}
\newcommand{\CalAvg}{2.15\xspace}
\newcommand{\CalHAvg}{2.38\xspace}
\newcommand{\QAUCAvgHigh}{0.578\xspace}
\newcommand{\AUCAvgRaw}{0.566\xspace}
\newcommand{\AUCFin}{0.541\xspace}
\newcommand{\QAUCFinLow}{0.468\xspace}
\newcommand{\QAUCFinHigh}{0.609\xspace}
\newcommand{\AUCCond}{0.596\xspace}
\newcommand{\WAUCCond}{0.563\xspace}
\newcommand{\CalCond}{1.14\xspace}
\newcommand{\CalHCond}{1.37\xspace}
\newcommand{\AUCLrAvg}{0.843\xspace}
\newcommand{\LLGain}{1.3\xspace}
\newcommand{\LLGainLr}{0.3\xspace}
\newcommand{\LLGainGb}{0.2\xspace}
\newcommand{\LLDiffCondSE}{0.10\xspace}
\newcommand{\LLDiffLrSE}{0.02\xspace}
\newcommand{\LLDiffGbSE}{0.04\xspace}
\newcommand{\WDiffCond}{0.0092\xspace}
\newcommand{\WDiffCondSE}{0.0003\xspace}
\newcommand{\WDiffGb}{0.0021\xspace}
\newcommand{\WDiffGbSE}{0.0003\xspace}
\newcommand{\CalRedCond}{1.01\xspace}
\newcommand{\CalRedCondLo}{0.78\xspace}
\newcommand{\CalRedCondHi}{1.18\xspace}
\newcommand{\ECEAvg}{1.47\xspace}
\newcommand{\ECECond}{1.41\xspace}
\newcommand{\ECEGbFull}{0.11\xspace}
\newcommand{\DecompBetter}{8\xspace}
\newcommand{\DecompCells}{15\xspace}
\newcommand{\DecompPlaysBetter}{53\xspace}
\newcommand{\AbsCorrBetter}{2.6\xspace}
\newcommand{\AbsCorrWorse}{0.6\xspace}
\newcommand{\GainBetter}{2.4\xspace}
\newcommand{\LossWorse}{0.5\xspace}
\newcommand{\CalHardLowObs}{5.5\xspace}
\newcommand{\CalHardLowAvg}{10.4\xspace}
\newcommand{\CalHardLowCond}{6.6\xspace}
\newcommand{\CalHardLowClear}{8\xspace}
\newcommand{\PortHardLowObs}{22.7\xspace}
\newcommand{\PortHardLowA}{22.5\xspace}
\newcommand{\PortHardLowFailObs}{4.1\xspace}
\newcommand{\PortHardLowB}{5.2\xspace}
\newcommand{\CalHardHighObs}{18.3\xspace}
\newcommand{\CalHardHighAvg}{10.7\xspace}
\newcommand{\CalHardHighCond}{14.9\xspace}
\newcommand{\CalHardHighClear}{46\xspace}
\newcommand{\CalHardHighRes}{+3.5\xspace}
\newcommand{\CalHardHighSuccCond}{0.0\xspace}
\newcommand{\PortHardHighObs}{32.9\xspace}
\newcommand{\PortHardHighA}{26.0\xspace}
\newcommand{\PortEasyLowFailObs}{8.0\xspace}
\newcommand{\PortEasyLowB}{5.4\xspace}
\newcommand{\PortEasyLowFinObs}{14.4\xspace}
\newcommand{\PortEasyHighFinObs}{11.8\xspace}
\newcommand{\WSpreadLowAvg}{0.552\xspace}
\newcommand{\WSpreadLowCond}{0.556\xspace}
\newcommand{\WSpreadHighAvg}{0.556\xspace}
\newcommand{\WSpreadHighCond}{0.570\xspace}
\newcommand{\ProfGainLarge}{2.2\xspace}
\newcommand{\ProfSmallCondAbs}{0.1\xspace}
\newcommand{\ProfSmallBlendAbs}{0.11\xspace}
\newcommand{\ProfLargeBlend}{2.2\xspace}
\newcommand{\CalEasyLowRes}{+1.4\xspace}
\newcommand{\CalEasyLowSuccAvg}{$-$1.1\xspace}
\newcommand{\SplitCondMin}{1.3\xspace}
\newcommand{\SplitCondMax}{1.4\xspace}
\newcommand{\SplitGbMin}{0.20\xspace}
\newcommand{\SplitGbMax}{0.23\xspace}
\newcommand{\SplitWGbMin}{0.0021\xspace}
\newcommand{\SplitWGbMax}{0.0026\xspace}
\newcommand{\TopN}{17,281\xspace}
\newcommand{\NCandidates}{1.73~million\xspace}
\newcommand{\HardShareAll}{25\xspace}
\newcommand{\TopHardAvg}{11\xspace}
\newcommand{\TopHardLow}{0.4\xspace}
\newcommand{\TopHardHigh}{22\xspace}
\newcommand{\TopHardFin}{96\xspace}
\newcommand{\TopOnlyCondLowLike}{18.4\xspace}
\newcommand{\TopOnlyAvgLowLike}{12.7\xspace}
\newcommand{\TopWithinLowN}{3,984\xspace}
\newcommand{\TopWithinLowDiff}{+6.6\xspace}
\newcommand{\TopWithinLowSE}{0.6\xspace}
\newcommand{\TopOnlyCondHighLike}{35.2\xspace}
\newcommand{\TopOnlyCondHighPlays}{26,724\xspace}
\newcommand{\TopOnlyAvgHighLike}{30.9\xspace}
\newcommand{\TopOnlyAvgHighPlays}{15,671\xspace}
\newcommand{\TopWithinHighN}{3,352\xspace}
\newcommand{\TopWithinHighDiff}{+2.6\xspace}
\newcommand{\TopWithinHighSE}{0.8\xspace}
\newcommand{\RobHardGapMin}{33.2\xspace}
\newcommand{\RobHardGapMax}{56.0\xspace}
\newcommand{\RobEasyGapMax}{4.9\xspace}
\newcommand{\LabelEasyFin}{12.6\xspace}
\newcommand{\LabelSuperFin}{57.5\xspace}
\newcommand{\LabelEasyFail}{5.9\xspace}
\newcommand{\LabelSuperFail}{6.2\xspace}
\newcommand{\LabelEasyAll}{11.8\xspace}
\newcommand{\LabelSuperAll}{11.0\xspace}
\newcommand{\LabelSuperClear}{9.4\xspace}
\newcommand{\LabelEasyClear}{87.7\xspace}
\newcommand{\StdHardPRMin}{77th\xspace}
\newcommand{\StdHardThreeMin}{91\xspace}
\newcommand{\StdRawPRMax}{62nd\xspace}
\newcommand{\StampBeatBefore}{3.5\xspace}
\newcommand{\StampGoodBefore}{5.5\xspace}
\newcommand{\StampToughAfter}{5.3\xspace}
\newcommand{\TrPraisePraiseBA}{68\xspace}
\newcommand{\TrPraisePraiseBB}{51\xspace}
\newcommand{\TrCompCompRev}{52\xspace}
\newcommand{\TrCompCompAA}{25\xspace}
\newcommand{\IntervalBBMedianMin}{0.6\xspace}
\newcommand{\IntervalAAMedianMin}{0.2\xspace}
\newcommand{\IntervalRevPNinetyDays}{53\xspace}
\newcommand{\IntFwdMidPraise}{+17.9\xspace}
\newcommand{\IntFwdMidComplaint}{$-$13.0\xspace}
\newcommand{\IntFwdLongPraise}{+15.9\xspace}
\newcommand{\IntFwdLongComplaint}{$-$12.6\xspace}
\newcommand{\IntRevMidPraise}{$-$14.2\xspace}
\newcommand{\IntRevMidComplaint}{+8.1\xspace}
\newcommand{\IntRevLongPraise}{$-$16.9\xspace}
\newcommand{\IntRevLongComplaint}{+10.1\xspace}
\newcommand{\AdjPraise}{+17.1\xspace}
\newcommand{\RevAdjPraise}{$-$14.4\xspace}
\newcommand{\CalHardLowGb}{5.7\xspace}
\newcommand{\CalHardHighGb}{18.7\xspace}
\newcommand{\SplitWCondMin}{0.0090\xspace}
\newcommand{\SplitWCondMax}{0.0095\xspace}
\newcommand{\SplitCalCondMin}{1.03\xspace}
\newcommand{\SplitCalCondMax}{1.29\xspace}
\newcommand{\SplitCalAvgMin}{2.05\xspace}
\newcommand{\SplitCalAvgMax}{2.31\xspace}
\newcommand{\ThreadLikeBeaten}{64.9\xspace}
\newcommand{\ThreadLikeUnbeaten}{34.5\xspace}
\newcommand{\ThreadLikeForward}{63.5\xspace}
\newcommand{\ThreadLikeReverse}{81.1\xspace}
\newcommand{\StdAggThreeMin}{18\xspace}
\newcommand{\StdAggThreeMax}{19\xspace}
\newcommand{\CalMidLowObs}{10.2\xspace}
\newcommand{\CalMidLowAvg}{12.8\xspace}
\newcommand{\CalMidLowCond}{9.8\xspace}
\newcommand{\CalMidHighObs}{15.2\xspace}
\newcommand{\CalMidHighAvg}{12.7\xspace}
\newcommand{\CalMidHighCond}{15.2\xspace}
\newcommand{\DecLowSuccAvg}{$-$3.85\xspace}
\newcommand{\DecHighRes}{+3.47\xspace}
\newcommand{\DecHighSuccAvg}{+4.10\xspace}
\newcommand{\DecHighSuccCond}{$-$0.04\xspace}
\newcommand{\DecHighErrAvg}{+7.57\xspace}
\newcommand{\DecHighErrCond}{+3.43\xspace}
\newcommand{\RelGbMin}{0.4\xspace}
\newcommand{\RelGbMax}{71\xspace}

\title{Beat It, Then Like It:\\What Online Ratings Tell Users Who Might Fail}

\author{
  Zihan Chen \\
  Stevens Institute of Technology \\
  Hoboken, NJ, USA \\
  \texttt{zchen61@stevens.edu} \\
  \And
  Zhaoqi Cheng \\
  Worcester Polytechnic Institute \\
  Worcester, MA, USA \\
  \texttt{zcheng3@wpi.edu} \\
  \And
  Kaige Gao \\
  Binghamton University \\
  Binghamton, NY, USA \\
  \texttt{kgao13@binghamton.edu} \\
}

\begin{document}
\maketitle

\begin{abstract}
Online platforms collapse user evaluations into a single average rating that guides consumer choices, algorithmic rankings, and creator rewards. Yet many rated digital products, such as game levels, online courses, and AI-assisted tasks, require skill and can end in failure. For such products, an average rating confounds how favorably successful users evaluate a product with how many succeed. Drawing on self-selection and expectation--disconfirmation theories, this study investigates how consumption outcomes shape individual evaluations and aggregate rating decision support, using Super Mario Maker 2 server records (\NPlays{} plays and \NComments{} comments). Players who complete a level endorse it far more often than players who fail, and this outcome gap widens with difficulty, reaching \LikeClearHard\% versus \LikeFailHard\% in the hardest decile. Within the same player and level, praise in comments rises from \PraiseBefore\% to \PraiseAfter\% when the status flag switches from unbeaten to beaten and falls from \RevPraiseFirst\% to \RevPraiseSecond\% when a past finisher later comments under an unbeaten flag: expressed evaluations shift with the immediate outcome, alongside selection on persistence. Because few users complete hard levels, pooled ratings rank the hardest decile lowest (\PRRawHard{} percentile), whereas a common completion share ranks it highest (\PRCfHard{} percentile). Conditioning outcome-separated like rates on a held-out user's estimated completion probability removes this outcome-composition bias, nearly halves group-level calibration error, and improves personalized top-$N$ recommendation lists, while within-outcome taste heterogeneity remains. These findings establish boundary conditions for when rating and recommender decision-support systems should display pooled, outcome-separated, or personalized scores.
\end{abstract}


\section{Introduction}
\label{sec:intro}

Online rating systems are among the most consequential decision-support architectures that digital platforms operate. Whether expressed as a like on a user-generated game level, a star rating on an online course, or a thumbs-up on an AI assistant's response, individual evaluations are routinely collapsed into a single summary score that informs consumer choice, governs algorithmic rankings, and allocates creator rewards \citep{dellarocas2003,tadelis2016}. Standard rating aggregation rests on an implicit assumption of homogeneous consumption: every rater evaluates the same underlying product experience, so differences across raters can be averaged away to recover a common quality signal. Yet a rapidly growing class of digital products requires user skill or effort and carries a non-trivial risk of failure: a game level may be completed or abandoned, an online course passed or failed, a fitness program maintained or dropped, and a programming task resolved with an AI assistant or left broken. In Super Mario Maker 2---a platform on which players have uploaded \NLevelsAll{} levels for other users to play---every item in the catalog has this structure. When users can fail, raters of the same product have not experienced the same outcome, yet the platform displays the same unconditional average to every prospective user.

This information compression occurs even though the platform's operational database typically records more than the rating interface displays. Server logs that store a user's evaluative verdict almost always record whether the user succeeded---whether they cleared the level, completed the course, or resolved the task. Collapsing evaluations across outcomes into a single average conflates two distinct quantities: how favorably the product is evaluated by users who succeed with it, and the share of users who achieve success. As a consequence, an unconditional rating average confounds product appeal conditional on completion with product accessibility, penalizing challenging products in platform rankings and misinforming prospective users whose capability differs from the historical rater pool.

Existing scholarship on online ratings and reputation systems has examined rating distortion primarily through the lens of pre-consumption self-selection. Foundational studies demonstrate that early buyers hold different preferences from later consumers \citep{li2008}, that consumers with extreme experiences are disproportionately likely to submit reviews \citep{hu2009,hu2017}, that who acquires a product and who chooses to review it are distinct sources of selection \citep{hu2017,jinna2025bias}, that online ratings track the wider population's perceptions of quality only imperfectly \citep{gao2015}, and that unadjusted averages mislead consumers who interpret them as unbiased signals of vertical quality \citep{delanghe2016,chen2021,xu2026}. Across this literature, as well as in studies of sequential social influence, reference points, and expectation disconfirmation \citep{godes2012,muchnik2013,ho2017,kokkodis2020,jha2021,nam2020}, the heterogeneity that shapes ratings and reviews arises prior to or at the point of entry into the rating pool. Products subject to failure introduce a post-entry divergence that entry-selection models do not address: after adopting a product, users partition into successful and unsuccessful outcomes, and their evaluations may diverge sharply across those outcomes.

Two competing theoretical mechanisms can explain why successful users evaluate a product more favorably than unsuccessful users, with contrasting implications for rating transportability. Under \emph{selection on persistence}, individual evaluations of a product are fixed prior to completion: users who already find a product appealing persist through repeated attempts until they succeed, whereas dissatisfied users quit early. On this view, the favorable ratings of finishers reflect post-entry survival selection by an enthusiastic subset of fans whose preferences need not generalize to other users. Under \emph{outcome-dependent evaluation}, by contrast, the consumption outcome itself alters the user's expressed verdict---either by shifting experienced performance relative to expectations \citep{oliver1980,bhattacherjee2001,cho2015} and enhancing perceived competence through effort justification \citep{norton2012,mochon2012}, or by altering immediate affective states and reporting propensities at the moment of evaluation \citep{baron1988,kahneman1993,schwarz1983}. Recent studies show that pooling distinct rater groups can invert rankings and obscure match value \citep{bondi2025,xu2026} and that how and when rating information is displayed changes how consumers use it \citep{qahrisaremi2025,camilleri2020}, while recommender systems personalize forecasts using tastes and pre-consumption contexts \citep{koren2009,adomavicius2005context}. Task completion, by contrast, is an endogenous outcome of consumption that must be forecast for prospective users.

This study addresses three research questions. First, how strongly does a user's evaluation of a product depend on whether the user succeeded with it, and how does this dependence affect aggregate product rankings across difficulty levels? Second, does the outcome gap between finishers and non-finishers reflect selection on persistence alone, or does the same user express different verdicts under different consumption outcomes? Third, under what conditions does an unconditional aggregate rating misinform a prospective user, and how effectively can outcome-separated and success-conditioned ratings improve decision support?

To answer these questions, we develop a formal decomposition of aggregate rating error and test its predictions using Nintendo's server records for Super Mario Maker 2 (\NPlays{} player--level interactions and \NComments{} time-stamped comments). Unlike \citet{furia2025} and \citet{brandle2025}, who analyze level-level aggregates, our data link each player's completion outcome directly to that player's own like and comment history. By the law of total probability, a level's aggregate like rate $L_j$ is a weighted average of the like rate among finishers ($A_j$), weighted by the level's \emph{clear share} ($s_j$), and the like rate among non-finishers ($B_j$), weighted by $(1-s_j)$. For a prospective viewer $k$ whose completion probability $p_{kj}$ differs from $s_j$, the forecast error of the aggregate rating decomposes into an \emph{outcome-composition term}, $(p_{kj}-s_j)(A_j-B_j)$, and a \emph{within-outcome remainder} reflecting taste differences among users with the same outcome. Platform telemetry can eliminate the composition term by weighting $A_j$ and $B_j$ by $p_{kj}$, and the resulting forecast is accurate to the extent that outcome-specific evaluations transfer across users.

Our three-stage empirical analysis yields three principal findings:
\begin{enumerate}
  \item \emph{The outcome gap and catalog ranking reversal:} Finishers endorse levels at a far higher rate than non-finishers, and this gap widens dramatically with difficulty. In the hardest decile of levels, \LikeClearHard\% of finishers like the level compared with \LikeFailHard\% of non-finishers (versus \LikeClearEasy\% and \LikeFailEasy\% in the easiest decile), a difference that remains \FEHard{} percentage points after absorbing two-way player and level fixed effects. Because few players complete hard levels, the unconditional aggregate like rate places the hardest decile lowest in the catalog (\PRRawHard{} percentile on average). When standardized to a common clear share with empirical Bayes shrinkage, the hardest decile rises to the \PRCfHard{} percentile---the highest of any tier---and the hardest three deciles expand from \TopOneHardRaw\% to \TopOneHardCf\% of the catalog's top 1\% of levels.
  \item \emph{Within-person state dependence versus selection:} Longitudinal comparisons of repeated comments by the same player on the same level demonstrate that expressed verdicts shift bidirectionally with the immediate completion state. When a player's comment flag switches from unbeaten to beaten, praise stamps rise from \PraiseBefore\% to \PraiseAfter\% (+\DidPraise{} percentage points net of placebo drift); conversely, when a player who previously beat a level comments under an unbeaten flag during a subsequent attempt, praise falls from \RevPraiseFirst\% to \RevPraiseSecond\% ($-$\DidRevPraiseAbs{} points net of placebo). Pre-completion complaints rise steeply with difficulty but collapse to a uniform floor of \DoseCompAfterMin\%--\DoseCompAfterMax\% once a level is beaten. At the same time, eventual finishers express warmer initial unbeaten verdicts than non-finishers (\SelPraiseBeat\% versus \SelPraiseNever\% praise), confirming that selection on persistence coexists with state-dependent evaluation.
  \item \emph{Out-of-sample transportability and boundary conditions:} Conditioning outcome-separated like rates on a held-out player's predicted completion probability ($p_{kj}A_j+(1-p_{kj})B_j$) nearly halves group-level calibration error across ability-by-difficulty cells (from \CalAvg{} to \CalCond{} percentage points) and improves out-of-sample discrimination (AUC \AUCCond{} versus \AUCAvg). On the hardest three deciles of levels, observed like rates range from \CalHardLowObs\% in the lowest ability quintile to \CalHardHighObs\% in the highest; the pooled aggregate predicts roughly \CalHardLowAvg\%--\CalHardHighAvg\% for both, whereas the success-conditional score tracks this divergence (\CalHardLowCond\% and \CalHardHighCond\%) and significantly improves user endorsement of top-1\% recommended lists. Consistent with our theoretical boundary condition, gains concentrate where $(p_{kj}-s_j)(A_j-B_j)$ is large, while outcome-separated rates also provide a stable log-loss reduction (\SplitGbMin\%--\SplitGbMax\%) when embedded inside full gradient-boosted personalization models.
\end{enumerate}

This study makes three theoretical contributions to the information systems literature. First, it extends theories of rating self-selection and word-of-mouth informativeness \citep{li2008,hu2017,gao2015,chen2021} from pre-consumption entry selection to post-entry consumption outcomes, showing how unconditional rating aggregation confounds product appeal with product accessibility and why sample correction, standardized product ranking, and personalized user forecasting diverge on challenging goods. Second, it advances expectation--disconfirmation and system-evaluation theory \citep{bhattacherjee2001,ho2017,guan2023,jha2021} by isolating within-person bidirectional shifts in expressed verdicts across completion states, demonstrating that collected ratings reflect transient outcome contexts alongside enduring user preferences. Third, it contributes to the design of rating and recommendation decision-support systems \citep{adomavicius2005context,hevner2004,gregor2013,xu2026,qahrisaremi2025} by formalizing and empirically validating the error decomposition that governs when pooled, outcome-separated, and success-conditioned ratings best support user decisions.

The remainder of the paper is organized as follows. Section~\ref{sec:lit} reviews the related literature, and Section~\ref{sec:framework} develops the conceptual framework and propositions. Section~\ref{sec:setting} describes the empirical setting, data, and empirical strategy. Section~\ref{sec:results} presents the empirical results. Section~\ref{sec:discussion} discusses theoretical and practical implications, boundary conditions, and future research directions, and Section~\ref{sec:conclusion} concludes.

\section{Related Literature}
\label{sec:lit}

This section synthesizes the four research streams that inform our investigation: how self-selection shapes the informativeness of aggregate online ratings, what pooled averages conceal and how alternative rating displays affect decisions, how consumption outcomes and expectation disconfirmation influence individual evaluations, and how recommender systems personalize predictions across user contexts.

\subsection{Self-selection and the informativeness of aggregate ratings}

Online ratings influence consumer choice across nearly every digital marketplace, with well-documented effects on product demand \citep{chevalier2006,dellarocas2003,tadelis2016}. Consumers rely heavily on average ratings as summary cues of vertical quality, often weighting them more strongly than their statistical validity warrants \citep{delanghe2016}. Consequently, a substantial body of information systems and marketing scholarship examines how faithfully aggregate ratings reflect underlying quality, locating potential distortions in \emph{who} chooses to rate and \emph{when}. Early adopters hold systematically different preferences from later buyers, causing early rating averages to misinform subsequent consumers \citep{li2008}, while consumers with extreme experiences are disproportionately likely to post reviews, generating J-shaped rating distributions \citep{hu2009,hu2017,schoenmueller2020}. Related work examines sample representativeness in healthcare ratings \citep{gao2015}, sequential dynamics and social influence \citep{godes2012,moe2012,muchnik2013,lee2015}, heterogeneous geographic reference points \citep{kokkodis2020}, and rating inflation over time \citep{filippas2022}.

The unifying mechanism across this literature is self-selection into the rating sample: consumers who acquire a product expect to enjoy it, and those who submit reviews hold stronger opinions than non-reviewers \citep{hu2017}. Because prospective buyers rarely adjust for earlier raters' idiosyncratic preferences, pooled averages exhibit upward bias, particularly for niche products \citep{chen2021}, even though self-selection can also raise the usefulness of reviews by adding a screening function \citep{xie2024}. When raters differ in stringency or susceptibility to social influence, statistical aggregation adjustments can recover a cleaner signal of vertical quality \citep{dai2018}; similarly, when novices and experts apply different evaluation standards, pooling them compresses differences in average ratings and can invert product rankings \citep{bondi2025}. Throughout these models, however, the heterogeneity that distorts aggregate ratings is predetermined prior to or at the point of entry into the rating pool.

Recent work extends this inquiry past initial acquisition. Using platform telemetry on game ownership, playtime, and review submission, \citet{jinna2025bias} separate the decision to submit a review from review valence, showing that usage duration predicts review incidence but, once that decision is accounted for, not whether the resulting evaluation is positive. Whereas playtime measures the volume of interaction, the present study examines the qualitative outcome of interaction---whether the user succeeded or failed. A parallel stream of research investigates what pooled averages conceal and how alternative rating displays affect decision making. Prior studies demonstrate that pooled restaurant ratings obscure systematic differences between tourists and local residents \citep{xu2026}, that displaying temporal rating trends alters purchase choices \citep{qahrisaremi2025}, that the weight consumers give a review score depends on when it is presented \citep{camilleri2020}, and that an aggregated rating in conflict with an individual review lowers that review's perceived credibility and diagnosticity \citep{qiu2012}. Yet existing display research varies how ratings are presented or partitions raters by static traits and pre-existing situational contexts, not by an endogenous consumption outcome that must be forecast for prospective users.

\subsection{Consumption outcomes and individual evaluations}

Expectation--disconfirmation theory provides a primary theoretical lens for understanding why consumption outcomes alter user evaluations. In this paradigm, post-consumption satisfaction is governed by the discrepancy between experienced performance and prior expectations \citep{oliver1980,bhattacherjee2001}, and information systems research has applied it widely to satisfaction with products and services and to intentions to continue using them \citep{lin2012}. In the online rating literature, empirical applications have focused predominantly on factors that shift prior expectations---including previously displayed ratings \citep{ho2017}, user-contributed photographs \citep{guan2023}, and posted prices \citep{sunada2026}---and on how the confirmation or disconfirmation of expectations shapes the way reviews are written \citep{jha2021} and whether consumers write positive or negative ones \citep{nam2020}.

When a product requires user skill or effort and can be failed, however, the second component of the disconfirmation model---experienced performance---varies endogenously across users of the exact same product. A player who completes a level and a player who fails it experience fundamentally different performance outcomes, analogous to educational settings in which students whose grades exceed expectations assign higher teaching evaluations \citep{cho2015}. Under this \emph{outcome-dependent evaluation} perspective, a user's expressed verdict is contingent on whether they succeeded, implying that the same individual would evaluate the same product differently under failure versus completion.

Behavioral research identifies both enduring and transient pathways connecting task completion to evaluative judgments. First, effort that culminates in success enhances valuation through effort justification and perceived competence \citep{festinger1957,norton2012,mochon2012}: consumers assign higher value to self-assembled products only when assembly succeeds. In information systems, the effort users perceive themselves investing in a healthcare dialogue-based agent also indirectly raises their perception of its usefulness \citep{ghasemi2023}. Second, retrospective and affective judgment heuristics place disproportionate weight on the outcome at the moment of evaluation: individuals evaluate decisions by their outcomes \citep{baron1988}, weight the conclusion of an episode heavily \citep{kahneman1993}, and draw on immediate affective states as evaluative information \citep{schwarz1983}. Under either pathway, an individual who has just completed a challenging task will express a more favorable evaluation than the same individual experiencing ongoing failure.

Interactive digital goods such as video games bring these dynamics to the forefront: play is structured around repeated failure redeemed by eventual mastery \citep{juul2013}, and players' enjoyment and engagement depend on felt competence, the difficulty of play, and their standing among other players \citep{ryan2006,schmierbach2014,huang2019,hyeong2020}. Examining level-level aggregates across three games including the original Super Mario Maker, \citet{brandle2025} document that level ratings peak at intermediate difficulty, while noting that their data on individual players were too limited to examine the role of success. Indeed, an alternative mechanism---\emph{selection on persistence}---predicts the same cross-sectional pattern without requiring outcomes to alter individual opinions: if users with high initial affinity for a product persist until they succeed while dissatisfied users abandon the product early, finishers will exhibit higher ratings purely through post-entry survival selection. Distinguishing these mechanisms requires longitudinal observations of the same user evaluating the same product across different completion states, linked to the aggregate ratings displayed to the market.

\subsection{Context-aware forecasting and implicit feedback}

Recommender systems predict individual user preferences from historical rating matrices \citep{adomavicius2005,koren2009}, though displayed predictions and raw engagement metrics can feed back into or diverge from underlying user utility \citep{cosley2003,adomavicius2022,kleinberg2024}. Context-aware recommendation frameworks incorporate situational variables known prior to consumption, such as time, location, or companion \citep{adomavicius2005context}. Task completion represents a distinct class of context: it is realized during consumption, remains unobserved at the time a recommendation is generated, and directly shifts the post-consumption rating. Utilizing completion as a context variable therefore requires combining outcome-separated product ratings with a user-specific forecast of completion probability. Because a binary like represents positive implicit feedback whereas its absence conflates dissatisfaction with non-response \citep{hu2008}, our empirical framework models the probability of a positive endorsement directly.

Research on algorithmic decision support further emphasizes that training labels must align with the target decision problem \citep{obermeyer2019,mullainathan2021,lakkaraju2017}. An unconditional like rate is conventionally interpreted as an item attribute, yet it summarizes the historical sample of users who attempted the item, whose completion probabilities need not match those of a new decision maker.

\subsection{The open research and design question}

Table~\ref{tab:perspectives} contrasts the four research streams. Self-selection research analyzes who enters the rating audience; disconfirmation research examines how prior expectations shift evaluations; display research disaggregates ratings by observable rater traits; and recommender research personalizes predictions using pre-consumption contexts. Products subject to failure introduce a post-entry consumption outcome that partitions raters after adoption and must be predicted for future users. Section~\ref{sec:framework} formalizes the competing explanations for outcome-based rating divergence and derives the conditions under which outcome-separated and success-conditioned forecasts improve upon pooled ratings.

\begin{table}[tp]
\caption{Research streams on what a rating tells the next user}
\label{tab:perspectives}
\centering
\tablesize
\begin{tabularx}{\textwidth}{>{\raggedright\arraybackslash}p{0.19\textwidth}>{\raggedright\arraybackslash}X>{\raggedright\arraybackslash}X>{\raggedright\arraybackslash}X}
\toprule
Stream & Question it asks & What separates raters & What it leaves open for products that users can fail \\
\midrule
Self-selection and the information role of ratings \citep{li2008,hu2017,chen2021} & What does an average tell later consumers when raters are a selected sample? & Who buys and who reports; preferences that differ between earlier and later consumers & An event after entry that sorts the audience into groups with different verdicts \\
\addlinespace
Disconfirmation and rating behavior \citep{ho2017,guan2023,nam2020} & How do expectations shape whether and what consumers rate? & What raters expected before consumption & Experienced performance that differs with the user's own outcome \\
\addlinespace
Rater groups and rating displays \citep{xu2026,bondi2025,qahrisaremi2025} & What does a pooled average hide, and what should a platform display? & Situations and traits known when the rating is given, such as traveling or experience & Groups formed by an outcome that must be forecast for a new user; when a separated display helps \\
\addlinespace
Personalized forecasting \citep{koren2009,adomavicius2005context} & What will this user think of this item? & Tastes, and contexts known before consumption & An outcome of consumption as an input to the forecast \\
\addlinespace
This paper & What does an average tell a new user of a product that can be failed, and when does separating ratings by outcome help? & The outcome each rater reached & A composition term and a remainder (Equation~\ref{eq:gapformula}) say when the pooled rating misleads and when the separated ratings come closer \\
\bottomrule
\end{tabularx}
\end{table}

\section{Conceptual Framework}
\label{sec:framework}

This section formalizes the relationship between individual completion outcomes and aggregate ratings. It first decomposes the unconditional like rate into outcome-specific components, next contrasts the competing behavioral explanations for why finishers and non-finishers evaluate products differently, and finally derives the out-of-sample forecast error of pooled versus success-conditioned ratings, yielding two testable propositions.

\subsection{Decomposition of the aggregate like rate}

Consider a player $i$ who attempts level $j$, either completes it ($C_{ij}=1$) or fails to complete it ($C_{ij}=0$), and either endorses it with a like ($\ell_{ij}=1$) or does not ($\ell_{ij}=0$). Among the historical players who attempted level $j$, let $s_j=\Pr(C_{ij}=1)$ denote the proportion who completed the level (the \emph{clear share}), $A_j=\Pr(\ell_{ij}=1\mid C_{ij}=1)$ denote the like rate among finishers, and $B_j=\Pr(\ell_{ij}=1\mid C_{ij}=0)$ denote the like rate among non-finishers. By the law of total probability, the unconditional aggregate like rate $L_j$ is
\begin{equation}
L_j \;=\; s_j\,A_j \;+\; (1-s_j)\,B_j .
\label{eq:decomp}
\end{equation}
Equation~\eqref{eq:decomp} highlights that an aggregate rating summarizes a specific historical audience characterized by its completion mix $s_j$. If finishers and non-finishers endorsed the level at identical rates ($A_j=B_j$), the outcome composition of raters would be inconsequential. When finishers evaluate the level more favorably ($A_j>B_j$), however, $L_j$ becomes a direct function of $s_j$: on high-difficulty levels where $s_j$ is small, the aggregate rating reflects primarily the evaluations of non-finishers. Consequently, pooling evaluations across outcomes systematically penalizes challenging products in aggregate rankings even when finishers evaluate them highly. Because a like represents an explicit positive endorsement whereas an omitted like may reflect dissatisfaction, indifference, or non-response, the analysis compares positive endorsement probabilities directly.

\subsection{Competing explanations for the outcome gap}
\label{sec:accounts}

Two primary mechanisms can generate a positive divergence between $A_j$ and $B_j$, and they carry distinct implications for longitudinal behavior and cross-user generalizability.

Under \emph{selection on persistence}, each user's underlying evaluation of a level is fixed prior to completion, and the act of completing the level does not alter that evaluation. Instead, users who find a level appealing persist through repeated attempts until they succeed, whereas users who dislike the level abandon it early. Finishers thus constitute a self-selected subsample of users with high baseline affinity for the level, extending selection bias from initial entry to post-entry persistence.

Under \emph{outcome-dependent evaluation}, the verdict a user expresses is contingent on the realized outcome of consumption. Three behavioral pathways can link completion to a more favorable expressed verdict: completion may elevate the user's enduring valuation through effort justification and restored competence \citep{norton2012,mochon2012}; it may shift the evaluation through immediate outcome bias and affective state at the moment of judgment \citep{baron1988,kahneman1993,schwarz1983}; or it may alter reporting propensity, prompting users to post praise upon succeeding and complaints while struggling. While all three pathways predict more favorable verdicts after completion than prior to completion, they differ when a user who has previously beaten a level subsequently engages with it without completing it: an enduring change in valuation predicts that evaluations remain elevated, whereas state-dependent affect and context-contingent expression predict that evaluations cool when the immediate context reverts to non-completion.

To isolate these two mechanisms in longitudinal data, a third confounding process must be accounted for: \emph{common temporal drift}. Evaluations may evolve over repeated interactions independently of completion---for example, as novelty dissipates or familiarity increases. If finishers spend more time with a level than non-finishers, temporal drift alone could contribute to a cross-sectional gap.

Table~\ref{tab:predictions} summarizes the empirical signatures that distinguish selection on persistence, common drift, and outcome-dependent evaluation across our analyses. First, within-person comparisons across comment threads test whether an individual's expressed verdict changes when their completion flag switches from unbeaten to beaten, relative to placebo pairs without a status change. Second, reversed threads---in which a player who previously completed a level later comments under an unbeaten flag---test whether verdicts revert when the immediate outcome context reverses. Third, linking initial unbeaten comments to ultimate completion status tests whether eventual finishers already exhibit higher baseline affinity prior to completion, as predicted by selection on persistence.

\begin{table}[tp]
\caption{Evidence and what each explanation implies}
\label{tab:predictions}
\centering
\tablesize
\begin{tabularx}{\textwidth}{>{\raggedright\arraybackslash}p{0.31\textwidth}>{\raggedright\arraybackslash}X>{\raggedright\arraybackslash}X>{\raggedright\arraybackslash}X>{\raggedright\arraybackslash}p{0.10\textwidth}}
\toprule
Evidence & Selection on persistence alone & Common drift & Outcome-dependent evaluation & Section \\
\midrule
Finishers like the level more than non-finishers & Yes & Possible & Yes & \ref{sec:gap} \\
\addlinespace
Comments turn warmer when the flag switches from not beaten to beaten & No & Only as much as in pairs without a switch & Yes & \ref{sec:flip} \\
\addlinespace
Comments turn cooler when the flag switches from beaten to not beaten & No & No & Yes, unless the change of opinion is lasting & \ref{sec:flip} \\
\addlinespace
Two comments under the same flag differ & No & Yes & No & \ref{sec:flip} \\
\addlinespace
Eventual finishers are warmer before beating the level & Yes & Not required & Not required & \ref{sec:flip} \\
\addlinespace
The two verdicts differ most on harder levels & Open & Open & Open; the side that moves depends on the pathway & \ref{sec:gap}, \ref{sec:flip} \\
\addlinespace
Past like rates match those of held-out players with the same outcome & Not implied & Not implied & Expected if tastes within an outcome are similar & \ref{sec:design} \\
\bottomrule
\end{tabularx}
\end{table}

\subsection{Transportability of ratings to a prospective viewer}

While Equation~\eqref{eq:decomp} describes past raters, a rating system serves as a decision-support signal for a prospective viewer $k$ with interaction history $H_k$. The target quantity that informs viewer $k$'s decision is their expected probability of liking level $j$:
\begin{equation*}
Q_{kj} \;=\; \Pr(\ell_{kj}=1\mid H_k) \;=\; p_{kj}\,A_{kj} \;+\; (1-p_{kj})\,B_{kj},
\end{equation*}
where $p_{kj}=\Pr(C_{kj}=1\mid H_k)$ denotes viewer $k$'s probability of completing level $j$, and $A_{kj}$ and $B_{kj}$ denote viewer $k$'s conditional like probabilities under completion and non-completion. Because $A_{kj}$ and $B_{kj}$ are unobserved prior to consumption, substituting the historical outcome-specific rates $A_j$ and $B_j$ yields the \emph{success-conditional score}:
\begin{equation}
\hat{Q}_{kj} \;=\; p_{kj}\,A_j \;+\; (1-p_{kj})\,B_j ,
\label{eq:conditional}
\end{equation}
which adjusts the pooled aggregate $L_j$ by $(p_{kj}-s_j)(A_j-B_j)$. Subtracting $L_j$ from the viewer's true expected endorsement probability $Q_{kj}$ yields an exact two-part error decomposition:
\begin{equation}
Q_{kj} - L_j \;=\; \underbrace{(p_{kj}-s_j)\,(A_j-B_j)}_{\text{composition term } D_{kj}} \;+\; \underbrace{p_{kj}(A_{kj}-A_j) + (1-p_{kj})(B_{kj}-B_j)}_{\text{within-outcome remainder } R_{kj}} .
\label{eq:gapformula}
\end{equation}
Equation~\eqref{eq:gapformula} characterizes both when the unconditional aggregate misinforms a prospective user and how much of that error outcome-based conditioning can eliminate. The composition term $D_{kj}$ scales with the product of the viewer's skill divergence from the historical audience $(p_{kj}-s_j)$ and the level's outcome gap $(A_j-B_j)$. For a high-ability player evaluating a difficult level, $p_{kj}\gg s_j$ and $A_j\gg B_j$, causing the pooled rating $L_j$ to severely understate expected satisfaction; for a low-ability player ($p_{kj}<s_j$), $L_j$ overstates expected satisfaction. The within-outcome remainder $R_{kj}$ captures taste and rating-propensity differences between viewer $k$ and past players who reached the same completion outcome. Two formal propositions follow directly from Equation~\eqref{eq:gapformula}.

\begin{proposition}
\label{prop:direction}
When outcome-specific evaluations transfer across users ($R_{kj}=0$) and finishers evaluate a product more favorably than non-finishers ($A_j>B_j$), the unconditional aggregate rating $L_j$ understates a prospective viewer's expected endorsement probability whenever $p_{kj}>s_j$ and overstates it whenever $p_{kj}<s_j$, by a magnitude proportional to both $(p_{kj}-s_j)$ and $(A_j-B_j)$.
\end{proposition}

\begin{proposition}
\label{prop:correction}
Relative to the target expectation $Q_{kj}$, the unconditional aggregate $L_j$ incurs an error of $D_{kj}+R_{kj}$, whereas the success-conditional score incurs an error of $R_{kj}$. Consequently, the success-conditional score yields a strictly smaller absolute forecast error if and only if $|R_{kj}|<|D_{kj}+R_{kj}|$, which holds whenever $D_{kj}$ and $R_{kj}$ share the same sign or when $|D_{kj}|>2|R_{kj}|$. Where the two terms have opposite signs and $|D_{kj}|\le 2|R_{kj}|$, the unconditional aggregate is at least as close.
\end{proposition}

Proposition~\ref{prop:direction} specifies the direction and magnitude of aggregation bias across heterogeneous users, while Proposition~\ref{prop:correction} establishes the boundary condition governing when telemetry-based outcome conditioning improves decision support.

Crucially, whether outcome-separated like rates transfer across users ($R_{kj}\approx 0$) depends directly on the behavioral mechanisms distinguished in Section~\ref{sec:accounts}. If the observed gap $A_j-B_j$ were driven entirely by selection on persistence---such that only ardent fans of a level persisted to completion while completion itself left evaluations unchanged---then a high-ability newcomer who completes the level effortlessly would not share past finishers' enthusiasm ($A_{kj}\ll A_j$), generating a large negative remainder $R_{kj}$. Conversely, if completion itself elevates expressed verdicts, historical outcome-specific rates carry structural information that generalizes to new users who achieve the same outcome. Section~\ref{sec:setting} details the data and empirical strategy used to test these predictions.

\section{Setting, Data, and Empirical Strategy}
\label{sec:setting}

\subsection{Super Mario Maker 2}

Super Mario Maker 2 is a platforming game for the Nintendo Switch, released in June 2019, in which users both design custom levels and play levels created by others. A creator builds a level in one of five visual styles, must complete it once to verify solvability before uploading, and publishes it to an online catalog. Players discover levels by browsing catalog rankings and search filters or by entering an endless-challenge mode that serves random levels within a selected difficulty tier. Each level's catalog profile displays the total number of players who have attempted it, its cumulative like count, and its \emph{clear rate} (the ratio of successful clears to total attempts), alongside a categorical difficulty label (Easy, Normal, Expert, or Super expert) that closely tracks the clear rate (Appendix~\ref{app:data}).

Players may attempt a level repeatedly and can submit a binary like or boo regardless of whether they complete it; in our sample, \NonFinLikeShare\% of all recorded likes originate from players who had not beaten the level as of data collection. Players may also post comments on a level in the form of short text, a hand-drawn illustration, or one of twelve standardized reaction stamps. Four stamps express positive evaluations (\emph{Nice!}, \emph{Good stuff!}, \emph{Wow!}, \emph{Cool idea!}), one expresses dissatisfaction (\emph{Seriously?!}), and the remaining seven convey situational reactions or warnings (\emph{So tough\ldots}, \emph{So close!}, \emph{Be careful!}, \emph{How?!}, \emph{EASY}, \emph{SPEEDRUN!}, \emph{Beat it!}). Crucially, every comment carries a binary flag that the data release documents as whether its author had beaten the level when the comment was posted.

Three institutional features make this environment particularly well suited to our research questions. First, task completion and evaluative endorsement are logged mechanically for every player--level interaction. Second, repeated comments by the same player on the same level carry microsecond timestamps and completion flags, enabling within-person, within-level comparisons across completion states. Third, level difficulty spans the full range, from levels completed by nearly every player to levels completed by almost none. Prior studies have used Super Mario Maker records at the level of aggregate catalog metrics: \citet{furia2025} relate level difficulty in Super Mario Maker 2 to level characteristics and to the topics and sentiment of comments, finding no consistent level-level association between likes and difficulty, while \citet{brandle2025} document an inverted-U relationship between level star shares and difficulty in the first Super Mario Maker title without player-level outcome records. By linking individual completion telemetry directly to individual likes and time-stamped comments, our data trace how evaluations vary with completion at the user--product level.

\subsection{Data and sample construction}

The empirical analysis uses a public archive of Nintendo's server records captured in February 2022 \citep{tgr2022}, comprising \NLevelsAll{} levels uploaded between \FirstUpload{} and \LastUpload{} with their official play, attempt, clear, like, and boo counts. For each level, the archive lists the individual players who attempted it together with binary indicators for completion and liking, along with \NCommentsAll{} time-stamped comments and \NPlayersAll{} player profiles containing lifetime counters of courses played, attempted, and cleared. Table~\ref{tab:measures} defines all variables and denominators, and Table~\ref{tab:sample} summarizes the sample construction.

\begin{table}[tp]
\caption{Measures and their denominators}
\label{tab:measures}
\centering
\tablesize
\begin{tabularx}{\textwidth}{>{\raggedright\arraybackslash}p{0.22\textwidth}>{\raggedright\arraybackslash}X>{\raggedright\arraybackslash}p{0.13\textwidth}}
\toprule
Measure & Definition & Used in \\
\midrule
Official clear rate & Official clears divided by official attempts, as shown on the level's page; every try counts as an attempt & Difficulty tenths \\
Play & One player--level record: the player played the level, whether they beat it ($C_{ij}$) and whether they liked it as of the data collection; repeated tries by the same player form one play & Sections~\ref{sec:gap}, \ref{sec:design} \\
Clear share $s_j$ & Recorded players who beat the level divided by recorded players & Sections~\ref{sec:gap}, \ref{sec:design} \\
Aggregate like rate $L_j$ & Recorded players who liked the level divided by recorded players & Sections~\ref{sec:gap}, \ref{sec:design} \\
Finishers' like rate $A_j$; non-finishers' like rate $B_j$ & Likers among the players who beat (did not beat) the level divided by the players who beat (did not beat) it & Sections~\ref{sec:gap}, \ref{sec:design} \\
Official likes (boos) per 100 plays & Official like (boo) count divided by the official count of plays, averaged over levels & Section~\ref{sec:gap} \\
Ability & Mean over a player's plays of beating the level minus the level's clear share & Sections~\ref{sec:gap}, \ref{sec:design} \\
Thread & All of one person's comments on one level, ordered by the creation time in the comment identifier & Section~\ref{sec:flip} \\
Comment flag $Z_{ijt}$ & Flag on a comment, documented as whether the author had beaten the level when commenting (Section~\ref{sec:setting}) & Section~\ref{sec:flip} \\
Verdict stamp & Praise (\emph{Nice!}, \emph{Good stuff!}, \emph{Wow!}, \emph{Cool idea!}), complaint (\emph{Seriously?!}), or situational (the other seven stamps) & Section~\ref{sec:flip} \\
\bottomrule
\end{tabularx}
\end{table}

The analysis of like rates, catalog rankings, and out-of-sample forecasts draws on the player--level interaction records, where each observation (a \emph{play}) records whether player $i$ ever completed level $j$ ($C_{ij}\in\{0,1\}$) and whether player $i$ liked level $j$ ($\ell_{ij}\in\{0,1\}$) as of data collection. Because the server archive truncates individual player lists at approximately 1,000 entries per level, computing outcome shares on highly popular levels would introduce truncation bias. The sample is therefore restricted to levels whose official counts of players, clears, and likes each lie below 1,000, which encompasses \ShareLevelsComplete\% of all uploaded levels and \SharePlaysComplete\% of official plays. Among retained levels, the recorded player lists match official totals closely: the count of recorded likers matches the official like count exactly on \LikeListExact\% of levels, and the median ratio of recorded to official counts is \ClearListMedian{} for finishers and \PlayListMedian{} for players (reflecting repeat clears and multiplayer sessions in the official counters). The outcome gap replicates on a count-concordant subsample in which recorded and official counts agree (Appendix~\ref{app:data}).

Because the interaction archive is partitioned into 77 equal-sized sequential upload files, sampling every third file yields 26 upload windows distributed evenly from June 2019 through December 2021 (excluding boundary levels split across adjacent files). Restricting to complete-record levels with at least \MinPlayers{} recorded players yields an estimation sample of \NPlays{} plays across \NPlayers{} players and \NLevels{} levels.

\begin{table}[tp]
\caption{Sample construction}
\label{tab:sample}
\centering
\tablesize
\begin{tabularx}{\textwidth}{>{\raggedright\arraybackslash}Xrr}
\toprule
\multicolumn{3}{l}{\emph{Levels and plays}} \\
Levels in the release & 26,609,725 levels & 1,512 million official plays \\
\quad with official players, clears and likes all below 1,000 & 26,540,275 levels & 73\% of official plays \\
\quad in the 26 sampled upload windows & 8,704,496 levels & \\
\quad with at least 20 recorded players (Sections~\ref{sec:gap}, \ref{sec:design}) & 4,305,223 levels & 290,337,581 plays, 4,843,721 players \\
Fixed-effects sample: a random quarter of players & 4,303,791 levels & 72,369,148 plays, 1,211,264 players \\
Out-of-sample evaluation (Section~\ref{sec:design}): a random tenth of players held out & & 28,970,783 plays, 484,046 players \\
\midrule
\multicolumn{3}{l}{\emph{Comments}} \\
Comments in the release & 31,915,052 comments & \\
\quad on levels with fewer than 1,000 comments, without makers' own & 27,512,792 comments & 24,646,628 threads \\
Threads with comments flagged both beaten and not beaten & 441,103 threads & 346,838 forward, 93,936 reversed, 329 other \\
Stamp pairs (Section~\ref{sec:flip}) & 79,563 forward & 13,156 reversed \\
\quad placebo pairs & 299,566 not beaten twice & 425,173 beaten twice \\
\bottomrule
\end{tabularx}
\par\vspace{4pt}
\begin{minipage}{\textwidth}\tablesize
\textit{Notes.} Official plays: Nintendo's count of a level's plays, which includes plays outside our sample. The 77 play files hold whole levels in upload order; we use every third file and drop the first and last level of each file, whose records can be split across files. Forward threads switch once from not beaten to beaten; reversed threads switch once from beaten to not beaten.
\end{minipage}
\end{table}

Two core constructs appear throughout the analysis. Product difficulty is measured by the level's official clear rate displayed on its catalog page, partitioned into deciles across all complete-record levels with at least \MinPlayers{} players (ranging from a clear rate below \CutOne\% in the hardest decile to above \CutNine\% in the easiest). User ability is measured by each player's mean completion residual across the levels they played---that is, the player's average of $(C_{ij}-s_j)$---which isolates skill from the difficulty of levels a player chooses to attempt (by contrast, Nintendo's raw lifetime clear ratio confounds skill with difficulty selection, correlating only \CorrAbilityLife{} with residualized ability; players of the hardest decile have a median raw lifetime clear rate of \LifeHard\% versus \LifeEasy\% on the easiest decile). The tables and figures label difficulty deciles as tenths and ability quintiles as fifths.

The longitudinal mechanism analysis draws on the comment records, retaining all comments on levels with fewer than 1,000 total comments (where comment lists are untruncated) and excluding creators' comments on their own levels. This yields \NComments{} comments by \NCommenters{} players across \NCommentLevels{} levels, of which \ShareStamp\% are standardized reaction stamps. All comments posted by a single player on a single level constitute a \emph{thread}. Each comment identifier encodes its creation timestamp to the microsecond; ordering comments at one-second resolution ensures a unique temporal sequence within every thread (across all \NClockComments{} records, the earliest comments precede their level's upload by just under six hours and never by more, the pattern of a comment clock that runs six hours behind the upload clock; a common offset preserves within-thread ordering and inter-comment intervals).

Two distinct completion indicators therefore appear in the data: $C_{ij}$, indicating whether player $i$ had beaten level $j$ in the play records by data collection (Sections~\ref{sec:gap} and~\ref{sec:design}), and $Z_{ijt}$, the binary flag attached to comment $t$ by player $i$ on level $j$ (Section~\ref{sec:flip}). Cross-table validation clarifies what $Z_{ijt}$ records: among commenters whose flags on a level all read beaten, \FlagValBeaten\% are recorded as finishers in the play table, compared with \FlagValUnbeaten\% among those whose flags all read unbeaten. Among the \NThreadsBoth{} multi-comment threads that exhibit both flag states, \ShareForward\% transition once from unbeaten to beaten (\emph{forward} threads), \ShareReverse\% transition once from beaten to unbeaten (\emph{reversed} threads), and only \NMixed{} switch more than once. Notably, \FlagValReverse\% of authors in reversed threads are recorded as finishers in the play table, indicating that $Z_{ijt}$ records the outcome context of the session in which the comment was posted rather than cumulative lifetime completion: a reversed thread arises when a player who previously beat a level replays it and posts a comment during an attempt that did not end in completion.

\subsection{Empirical strategy}
\label{sec:strategy}

The empirical analysis proceeds in three stages corresponding to our three research questions. First, to quantify the outcome gap net of unobserved user generosity and product quality, the baseline specification estimates a two-way fixed-effects linear probability model:
\begin{equation}
\ell_{ij} \;=\; \beta\,C_{ij} \;+\; \alpha_i \;+\; \gamma_j \;+\; \varepsilon_{ij},
\label{eq:twfe}
\end{equation}
where $\alpha_i$ and $\gamma_j$ denote player and level fixed effects, estimated across all plays of a random 25\% player subsample (\NFEPlays{} plays by \NFEPlayers{} players) with standard errors two-way clustered by player and level \citep{cameron2011}. To evaluate how outcome mixing affects catalog rankings, each level's percentile rank under the raw aggregate like rate $L_j$ is compared against a standardized like rate evaluated at the catalog median clear share (\SbarShare\%), applying empirical Bayes shrinkage to $A_j$ and $B_j$ toward the catalog-wide pooled rates to prevent small-sample noise on low-clear-rate levels \citep{efron1975}.

Second, to distinguish outcome-dependent evaluation from selection on persistence and common temporal drift (Table~\ref{tab:predictions}), the longitudinal analysis compares paired reaction stamps by the same player on the same level across different flag states $Z_{ijt}$. Forward threads (\NPairsBA{} stamp pairs) compare a player's first unbeaten stamp with their first subsequent beaten stamp, whereas reversed threads (\NPairsRev{} stamp pairs) compare a player's first beaten stamp with their first subsequent unbeaten stamp. Reaction stamps are classified into praise (\emph{Nice!}, \emph{Good stuff!}, \emph{Wow!}, \emph{Cool idea!}) and complaint (\emph{Seriously?!}), which align closely with play-table likes (\LikeByPraise\% like rate among players whose initial stamp expressed praise versus \LikeByComplaint\% among those who complained). To net out common temporal drift across repeated comments, forward switching pairs are differenced against a placebo group of threads with two consecutive unbeaten stamps (\NPairsBB{} pairs), and reversed switching pairs are differenced against a placebo group with two consecutive beaten stamps (\NPairsAA{} pairs), with standard errors clustered by player.

Third, to test Propositions~\ref{prop:direction} and~\ref{prop:correction}, an out-of-sample forecasting evaluation holds out a random 10\% sample of players (\NTestPlayers{} players with \NTestPlays{} plays) and estimates all level statistics ($A_j$, $B_j$, $s_j$, and $L_j$) exclusively from the remaining 90\% training sample (\NTrainPlays{} plays). Each held-out player's history is partitioned randomly into a \emph{profile} half (used to estimate player ability, baseline like propensity, and truncated-SVD latent taste factors \citep{cremonesi2010}) and a \emph{target} half to be predicted. The player's completion probability $p_{kj}$ is estimated non-parametrically from the empirical clear share of training players within a $20\times 20$ quantile grid of player ability and level clear share, achieving an out-of-sample completion AUC of \PClearAUC{} (versus \SClearAUC{} for $s_j$ alone). Out-of-sample like predictions compare three direct scores---the pooled aggregate $L_j$, the finishers' like rate $A_j$, and the success-conditional score $p_{kj}A_j+(1-p_{kj})B_j$---and benchmark them against fitted logistic and gradient-boosted tree models trained on half of the held-out players and evaluated on the remaining evaluation half (\NEvalPlays{} target plays by \NEvalPlayers{} players; Appendix~\ref{app:calib}).

\section{Empirical Results}
\label{sec:results}

\subsection{The Outcome Gap and Aggregate Rankings}
\label{sec:gap}

The first stage of the empirical analysis examines how strongly user endorsements depend on task completion across the difficulty spectrum, whether this relationship persists after controlling for player and level heterogeneity, and how outcome mixing shapes catalog rankings.

\subsubsection{The outcome gap across difficulty}

\begin{figure}[tp]
\centering
\includegraphics[width=\textwidth]{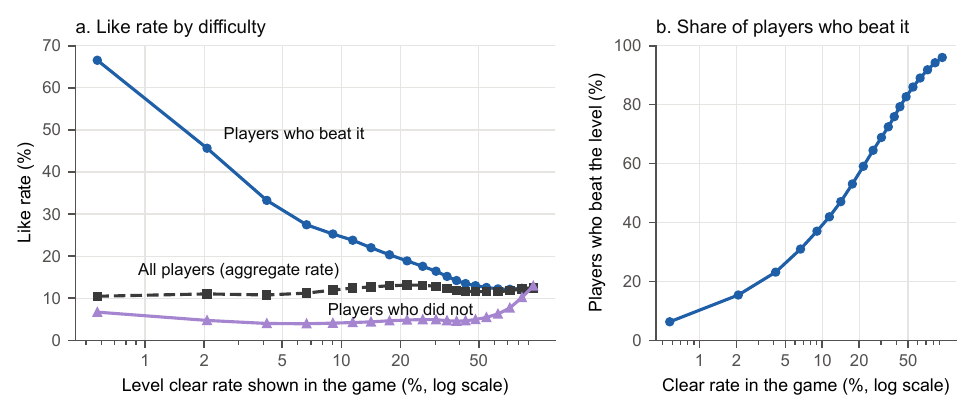}
\caption{Like rates by difficulty. Levels are grouped into twentieths by the clear rate shown in the game. Panel~a: like rate among players who beat the level, among players who did not, and among all players (the aggregate like rate). Panel~b: share of the level's players who beat it.}
\label{fig:gap}
\end{figure}

Across all \NPlays{} recorded plays, \ClearAll\% end in completion and \LikeAll\% result in a like. Finishers endorse a level \LikeClearAll\% of the time, compared with only \LikeFailAll\% among non-finishers. Figure~\ref{fig:gap} and Table~\ref{tab:gap} trace this divergence across difficulty deciles.

The endorsement rate among non-finishers remains uniformly low and nearly invariant to difficulty, ranging between \LikeFailMin\% and \LikeFailMax\% across all deciles except the easiest. By contrast, the endorsement rate among finishers increases steeply with difficulty. In the easiest decile, where \ClearEasy\% of players complete the level, finishers like the level \LikeClearEasy\% of the time---barely above the \LikeFailEasy\% rate among non-finishers. In the hardest decile, where only \ClearHard\% of players succeed, finishers like the level \LikeClearHard\% of the time, or \RatioHardEasy{} times the rate observed on the easiest levels (reaching \LikeClearVigOne\% in the hardest vigintile, where \ClearVigOne\% of players succeed). Consequently, the outcome gap $A_j-B_j$ expands from \GapEasy{} percentage points in the easiest decile to \GapHard{} percentage points in the hardest, driven primarily by heightened endorsement among players who overcome high difficulty.

\begin{table}[tp]
\caption{Like rates by difficulty: players who beat a level and players who did not}
\label{tab:gap}
\centering
\tablesize
\resizebox{\ifdim\width>\textwidth\textwidth\else\width\fi}{!}{%
\begin{tabular}{lrrrrrrrr}
\toprule
& Clear & Beat & \multicolumn{2}{c}{Like rate (\%)} & Fixed & Aggregate & \multicolumn{2}{c}{Percentile rank} \\
\cmidrule(lr){4-5}\cmidrule(lr){8-9}
Difficulty tenth & rate (\%) & it (\%) & Beat it & Did not & effects (pp) & like rate (\%) & Aggregate & Same clear share \\
\midrule
1 (hardest) & 1.2 & 10.5 & 52.3 & 5.8 & +39.6 (0.30) & 10.7 & 38 & 78 \\
2 & 5.4 & 27.0 & 30.0 & 4.0 & +24.4 (0.20) & 11.0 & 42 & 71 \\
3 & 10.2 & 39.5 & 24.5 & 4.2 & +19.0 (0.13) & 12.2 & 49 & 65 \\
4 & 15.8 & 50.1 & 21.1 & 4.5 & +15.4 (0.09) & 12.8 & 53 & 59 \\
5 & 23.7 & 61.8 & 18.2 & 4.9 & +12.9 (0.08) & 13.1 & 54 & 52 \\
6 & 32.4 & 70.7 & 15.8 & 4.8 & +11.4 (0.08) & 12.6 & 53 & 44 \\
7 & 40.7 & 77.7 & 13.8 & 4.6 & +10.4 (0.08) & 11.8 & 51 & 37 \\
8 & 51.3 & 84.4 & 12.8 & 5.2 & +9.6 (0.09) & 11.6 & 52 & 34 \\
9 & 67.1 & 90.4 & 12.2 & 6.9 & +8.1 (0.11) & 11.7 & 53 & 31 \\
10 (easiest) & 89.0 & 95.1 & 12.4 & 11.3 & +4.7 (0.15) & 12.3 & 56 & 31 \\
\bottomrule
\end{tabular}%
}
\par\vspace{4pt}
\begin{minipage}{\textwidth}\tablesize
\textit{Notes.} Levels grouped into tenths by the official clear rate (median shown). Beat it: share of recorded players who beat the level. Fixed effects: coefficient on beating the level in a regression of the like on beating it with player and level fixed effects, estimated separately in each tenth, in percentage points (standard error clustered by player and by level). Percentile rank: the average percentile of the tenth's levels when all levels are ranked by their aggregate like rate, and when each level's like rate is recomputed at the median clear share (\SbarShare\%) with its own like rates among players who beat it and who did not, each shrunk toward the pooled rate.
\end{minipage}
\end{table}

\subsubsection{Controlling for player and level fixed effects}

Estimating the two-way fixed-effects specification in Equation~\eqref{eq:twfe} isolates the outcome gap from time-invariant player generosity and baseline level appeal. Across the pooled sample, completing a level is associated with a like probability increase of \FEPooled{} percentage points (standard error \FEPooledSE). When estimated separately within each difficulty decile, the fixed-effects estimate rises from \FEEasy{} percentage points in the easiest decile to \FEHard{} percentage points in the hardest (Table~\ref{tab:gap}).

Within-player comparisons across difficulty tiers confirm that this pattern is not driven by sorting of difficulty-loving players. Among the \NWithinPlayers{} players with at least ten recorded plays who both completed and failed at least one level, and net of each player's own average like rate, the same player likes \WithinHardClear\% of the hardest-decile levels they complete versus \WithinEasyClear\% of the easiest-decile levels they complete, while liking only \WithinHardFail\% of the hardest levels they fail (below the \WithinEasyFail\% rate on easy levels they fail). This difficulty gradient among completed levels holds at both ends of the skill distribution: top-tercile ability players like \WithinHighHard\% of the hardest levels they beat versus \WithinHighEasy\% of the easiest, and bottom-tercile ability players exhibit corresponding rates of \WithinLowHard\% and \WithinLowEasy\%.

\subsubsection{Consequences of pooled aggregation for hard levels}

Because the clear share $s_j$ falls toward zero as difficulty increases, the unconditional aggregate like rate $L_j$ on challenging levels is dominated by the evaluations of non-finishers. As shown in Table~\ref{tab:gap}, the aggregate like rate is lowest in the hardest decile (\LikeHard\%) and peaks at intermediate difficulty (\LikeMax\%), even though finishers evaluate the hardest decile far more favorably than any other tier. This pattern offers an explanation for the inverted-U relationship between aggregate ratings and difficulty that \citet{brandle2025} document at the level of catalog averages for the first game of the series: in our data, neither $A_j$ nor $B_j$ peaks at intermediate difficulty, but their clear-share-weighted mixture $L_j$ does. Official server totals across all plays exhibit the same inversion, with the hardest decile receiving only \OffLikeHard{} official likes per 100 plays (versus \OffLikeMax{} at the intermediate peak) and more boos per 100 plays than the easiest decile (\OffBooHard{} versus \OffBooEasy).

Standardizing Equation~\eqref{eq:decomp} to a common clear share reveals the magnitude of this ranking distortion. When each level's empirical Bayes--shrunk outcome-specific rates ($\hat{A}_j$ and $\hat{B}_j$, where a level's finisher like rate counts as if it had \PriorKA{} extra finishers at the catalog pooled rate of \PriorMuA\%) are evaluated at the catalog median clear share (\SbarShare\%), the average percentile rank of the hardest decile reverses from the \PRRawHard{} percentile under raw aggregation to the \PRCfHard{} percentile---the highest of any decile (Table~\ref{tab:gap}). This reversal is driven by equalizing the completion weight rather than by shrinkage (evaluating the shrunk rates at each level's own clear share places the hardest decile at the \AggShrunkPR{} percentile). At the upper tail of the catalog, the hardest three deciles account for only \TopOneHardRaw\% of the top 1\% of levels under the raw aggregate like rate, compared with \TopOneHardCf\% under a common clear share (with a median of \FinTopCf{} recorded finishers per top-ranked level).

Split-sample validation confirms that the standardized ranking identifies genuinely high-appeal levels rather than finite-sample noise: when levels are ranked using a random half of players and evaluated on the held-out half, finishers in the held-out sample like \SplitFinLikeCf\% of the standardized top 1\% levels versus \SplitFinLikeRaw\% of the raw aggregate top 1\% (while unconditional like rates across all held-out players are comparable at \SplitLikeCf\% and \SplitLikeRaw\%). Robustness checks across upload cohorts, visual styles, popularity tiers, player experience, official difficulty labels, and count-concordant subsamples confirm the stability of the outcome gap, and alternative shrinkage, minimum-count, and clear-share choices confirm the ranking reversal (Appendix~\ref{app:robust}). Having established the cross-sectional divergence and its ranking consequences, Section~\ref{sec:flip} examines whether the gap reflects within-person state dependence or selection on persistence.

\subsection{Mechanism Check: Expressed Verdicts Follow the Recorded Outcome}
\label{sec:flip}

Because each play record captures only a player's cumulative status at data collection, cross-sectional comparisons cannot rule out the possibility that eventual finishers liked the level from the outset and persisted until completion (Section~\ref{sec:framework}). To separate state-dependent evaluation from selection on persistence and common temporal drift, this subsection analyzes longitudinal comment threads posted by the same player on the same level across completion states (Section~\ref{sec:strategy}).

\subsubsection{Bidirectional shifts in expressed verdicts}

\begin{figure}[tp]
\centering
\includegraphics[width=\textwidth]{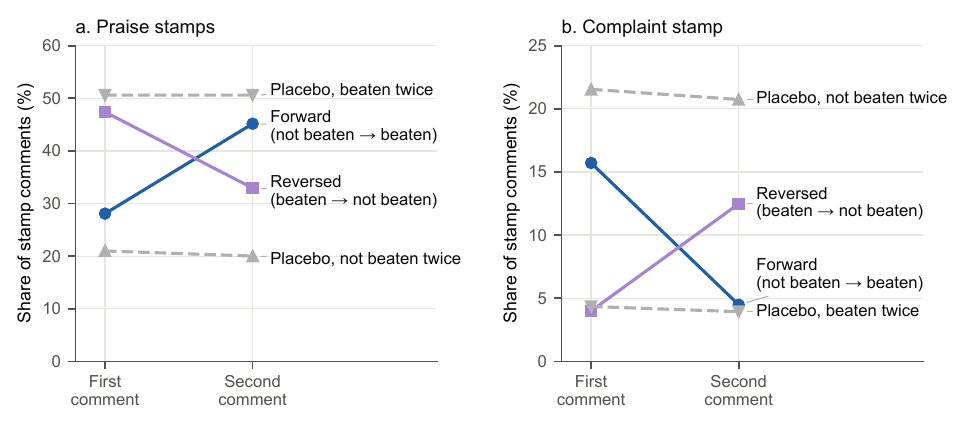}
\caption{The same person, the same level. Share of verdict stamps in a person's first and second comment on a level: flagged as not beaten and then as beaten (forward threads), flagged as beaten and then as not beaten (reversed threads), and two comments with the same flag (placebo pairs).}
\label{fig:flip}
\end{figure}

Table~\ref{tab:flip} and Figure~\ref{fig:flip} report the within-person comparisons across forward switching threads, reversed switching threads, and constant-flag placebo threads. In forward threads (switching from unbeaten to beaten), the share of reaction stamps expressing praise increases from \PraiseBefore\% prior to completion to \PraiseAfter\% after completion, while complaints decline from \ComplaintBefore\% to \ComplaintAfter\%. In reversed threads (where a player who had beaten a level later comments under an unbeaten flag), expressed evaluations move in the opposite direction: praise falls from \RevPraiseFirst\% to \RevPraiseSecond\% and complaints rise from \RevComplaintFirst\% to \RevComplaintSecond\%. By contrast, placebo pairs without a status switch remain nearly flat, moving by only \PraiseBB{} percentage points in praise and \ComplaintBB{} points in complaint across repeated unbeaten comments, and by \PraiseAA{} and \ComplaintAA{} points across repeated beaten comments.

Net of placebo drift, praise rises by \DidPraise{} percentage points (standard error \DidPraiseSE) and complaints fall by \DidComplaintAbs{} percentage points (standard error \DidComplaintSE) when the flag switches from unbeaten to beaten. Conversely, praise falls by \DidRevPraiseAbs{} percentage points (standard error \DidRevPraiseSE) and complaints rise by \DidRevComplaint{} percentage points (standard error \DidRevComplaintSE) when the flag reverts from beaten to unbeaten. Reweighting the placebo groups to match the switching groups' baseline verdict distribution, inter-comment time quartile (cut at \IntervalCutA, \IntervalCutB{}, and \IntervalCutC{} minutes), and level difficulty quintile sharpens the forward contrasts to \RwPraise{} and \RwComplaint{} percentage points and leaves the reversed contrasts at \RwRevPraise{} and \RwRevComplaint{} percentage points (Table~\ref{tab:flip}).

These bidirectional shifts hold even for comments posted less than one minute apart (praise rises by \LtOneFwdPraise{} points and complaints fall by \LtOneFwdComplaintAbs{} points across \LtOneFwdN{} forward pairs under one minute; praise falls by \LtOneRevPraiseAbs{} points and complaints rise by \LtOneRevComplaint{} points across \LtOneRevN{} reversed pairs under one minute; Appendix~\ref{app:stamps}), as well as when comparing the last comment immediately preceding a switch against the first comment following it. Stamp transition matrices reinforce the magnitude of this shift: among players whose initial unbeaten stamp was a complaint, a subsequent beaten stamp switches to praise \TrCompPraiseBA\% of the time (and repeats a complaint only \TrCompCompBA\% of the time), whereas an unbeaten placebo follow-up switches to praise only \TrCompPraiseBB\% of the time (and repeats a complaint \TrCompCompBB\% of the time; Appendix~\ref{app:stamps}). Across the full comment vocabulary, struggle and complaint stamps (\emph{Seriously?!} at \StampSeriouslyBefore\% and \emph{So tough\ldots} at \StampToughBefore\%) dominate prior to completion, whereas completion and praise stamps (\emph{Beat it!} at \StampBeatAfter\% and \emph{Good stuff!} at \StampGoodAfter\%) dominate afterward, accompanied by corresponding shifts in avatar facial expressions (happy or winking avatars rise from \FacePosBefore\% to \FacePosAfter\% in forward threads and fall from \FacePosRevFirst\% to \FacePosRevSecond\% in reversed threads, while confused or scared avatars move inversely from \FaceNegBefore\% to \FaceNegAfter\% and from \FaceNegRevFirst\% to \FaceNegRevSecond\%).

\begin{table}[tp]
\caption{The same person's stamps on the same level, under different flags}
\label{tab:flip}
\centering
\tablesize
\setlength{\tabcolsep}{4pt}
\resizebox{\ifdim\width>\textwidth\textwidth\else\width\fi}{!}{%
\begin{tabular}{lrrrrrrr}
\toprule
& & \multicolumn{3}{c}{Praise stamps (\%)} & \multicolumn{3}{c}{Complaint stamp (\%)} \\
\cmidrule(lr){3-5}\cmidrule(lr){6-8}
Pair of comments & Pairs & First & Second & Change & First & Second & Change \\
\midrule
Forward: not beaten $\rightarrow$ beaten & 79,563 & 28.1 & 45.2 & +17.1 (0.62) & 15.7 & 4.5 & $-$11.2 (0.39) \\
Reversed: beaten $\rightarrow$ not beaten & 13,156 & 47.4 & 32.9 & $-$14.5 (0.54) & 4.0 & 12.5 & +8.5 (0.31) \\
Placebo: not beaten, twice & 299,566 & 21.0 & 20.0 & $-$1.0 (0.10) & 21.5 & 20.7 & $-$0.8 (0.10) \\
Placebo: beaten, twice & 425,173 & 50.6 & 50.6 & 0.0 (0.48) & 4.3 & 3.9 & $-$0.4 (0.07) \\
\midrule
\multicolumn{8}{l}{\emph{Change relative to the placebo pairs that start in the same state}} \\
Forward $-$ placebo, not beaten twice & & & & +18.1 (0.63) & & & $-$10.4 (0.40) \\
\quad placebo reweighted & & & & +22.1 (0.64) & & & $-$12.7 (0.41) \\
Reversed $-$ placebo, beaten twice & & & & $-$14.4 (0.70) & & & +8.9 (0.32) \\
\quad placebo reweighted & & & & $-$14.0 (0.85) & & & +9.1 (0.33) \\
\bottomrule
\end{tabular}%
}
\par\vspace{4pt}
\begin{minipage}{\textwidth}\tablesize
\textit{Notes.} Each pair is two stamp comments by the same person on the same level, in time order. Forward: the first comment flagged as not beaten and the first flagged as beaten, in threads whose flag switches once in that direction. Reversed: the first comment flagged as beaten and the first later comment flagged as not beaten, in threads whose flag switches once in that direction. Placebo pairs: the first two comments in threads whose flag never changes. Forward and reversed pairs come from different threads. Praise: \emph{Nice!}, \emph{Good stuff!}, \emph{Wow!} or \emph{Cool idea!}; complaint: \emph{Seriously?!}. Changes in percentage points; standard errors clustered by person, and for differences computed from joint person-level influence because some people appear in both groups. Reweighted: placebo pairs weighted to the switching pairs' distribution of first-stamp verdict, quarter of time between the comments (cut at the quartiles of the forward pairs) and difficulty fifth; the standard errors treat the weights as fixed.
\end{minipage}
\end{table}

\subsubsection{Selection on persistence: Baseline differences in initial verdicts}

While the bidirectional switching results confirm state-dependent evaluation, linking comment threads to the play records also provides direct evidence of selection on persistence. Across \NLinked{} threads whose initial comment was an unbeaten reaction stamp (excluding reversed threads), players who ultimately completed the level by data collection expressed praise on their first unbeaten stamp \SelPraiseBeat\% of the time and complained \SelComplaintBeat\% of the time, compared with \SelPraiseNever\% praise and \SelComplaintNever\% complaint among players who had not completed the level by data collection (Table~\ref{tab:select}). Thus, users with a more favorable initial reaction while still unbeaten are more likely to persist to eventual completion.

Crucially, however, initial unbeaten verdicts do not predetermine the final like recorded in the play table. Among players whose initial unbeaten stamp was a complaint, \LikeComplaintBeat\% of eventual finishers ultimately liked the level, compared with \LikeComplaintNever\% of non-finishers; among players whose initial unbeaten stamp was already praise, ultimate like rates are high regardless of completion (\LikePraiseBeat\% and \LikePraiseNever\%). Controlling for level fixed effects and the initial unbeaten stamp verdict in a linear probability model, eventual completion remains associated with a \LPMCleared{} percentage point higher like rate (standard error \LPMClearedSE): players who began frustrated and went on to finish end up endorsing the level far more often than those who did not.

\begin{table}[tp]
\caption{First stamps flagged as not beaten, by whether the person is recorded as a finisher, and like status at collection}
\label{tab:select}
\centering
\tablesize
\begin{tabular}{lrrrr}
\toprule
& \multicolumn{2}{c}{Share of first stamps (\%)} & \multicolumn{2}{c}{Like status at collection (\%)} \\
\cmidrule(lr){2-3}\cmidrule(lr){4-5}
First stamp, flagged as not beaten & Finisher & Not a finisher & Finisher & Not a finisher \\
\midrule
Praise stamp & 29.7 & 16.2 & 68.2 & 67.0 \\
Complaint stamp & 16.5 & 23.7 & 35.6 & 16.6 \\
Situational stamp & 53.8 & 60.1 & 47.7 & 28.8 \\
\midrule
Threads & 212,795 & 489,863 & & \\
\bottomrule
\end{tabular}
\par\vspace{4pt}
\begin{minipage}{\textwidth}\tablesize
\textit{Notes.} Threads whose first comment was a stamp flagged as not beaten, in threads whose flag never switches back, linked to the person's play record for the level. Finisher: recorded as having beaten the level by the data collection. The like is recorded as of the collection, without a date. In a linear probability model with level fixed effects, being recorded as a finisher is associated with a like rate higher by 21.8 percentage points (standard error 0.3, clustered by level), holding the verdict of the first stamp fixed.
\end{minipage}
\end{table}

\subsubsection{Variation across difficulty and implications for aggregation}

\begin{figure}[!htbp]
\centering
\includegraphics[width=\textwidth]{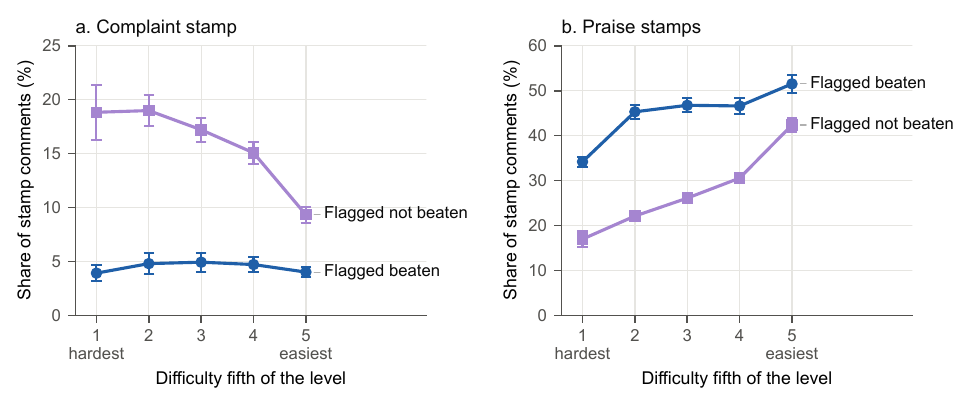}
\caption{Verdict stamps before and after the flag switches to beaten, by the level's difficulty. Forward pairs grouped into fifths of the catalog's difficulty tenths (1 = hardest two tenths). Panel~a: share of stamps that complain. Panel~b: share that praise. Bars: 95\% confidence intervals, clustered by person.}
\label{fig:dose}
\end{figure}

Breaking down the forward switching pairs across difficulty quintiles reveals a striking asymmetry between pre-completion and post-completion verdicts (Figure~\ref{fig:dose}). Under the unbeaten flag, expressed verdicts deteriorate sharply with difficulty: complaints rise from \DoseCompBeforeEasy\% on the easiest quintile to \DoseCompBeforeHard\% on the hardest, while praise falls from \DosePraiseBeforeEasy\% to \DosePraiseBeforeHard\%. Once the flag switches to beaten, however, complaints collapse across every difficulty tier to a uniform floor of \DoseCompAfterMin\% to \DoseCompAfterMax\% (a reduction of \DoseCompChangeHardAbs{} percentage points on the hardest quintile versus \DoseCompChangeEasyAbs{} points on the easiest), and praise rises to between \DosePraiseAfterMin\% and \DosePraiseAfterMax\% (increasing by \DosePraiseChangeRestMin{} to \DosePraiseChangeRestMax{} points on the four harder quintiles and \DosePraiseChangeEasy{} points on the easiest). Consequently, elevated complaints on difficult levels originate almost entirely from players commenting prior to completion; once players beat a level, they complain about the hardest levels no more frequently than about the easiest.

Taken together, the longitudinal evidence adjudicates among the competing explanations in Table~\ref{tab:predictions}. The opposite-signed shifts across forward and reversed switches rule out both pure selection on fixed evaluations and common temporal drift as explanations of the within-person changes, establishing that expressed verdicts respond directly to the immediate outcome context alongside baseline selection on persistence. For platform decision support, this state dependence implies that outcome-separated ratings capture genuine experiential differences between completion and failure that can inform prospective users, which Section~\ref{sec:design} tests on held-out players.

\subsection{Transporting Outcome-Separated Ratings to a Viewer}
\label{sec:design}

Given that individual evaluations depend strongly on completion (Section~\ref{sec:gap}) and shift directly with the outcome context (Section~\ref{sec:flip}), a platform rating system must determine how to aggregate past verdicts to inform a new user. Whereas the pooled aggregate $L_j$ weights outcome-specific ratings by the historical clear share $s_j$ and the finishers' like rate $A_j$ assumes certain completion, the success-conditional score in Equation~\eqref{eq:conditional} weights $A_j$ and $B_j$ by the prospective viewer's estimated completion probability $p_{kj}$. Following the out-of-sample protocol detailed in Section~\ref{sec:strategy}, this subsection evaluates Propositions~\ref{prop:direction} and~\ref{prop:correction} on held-out players.

\subsubsection{Out-of-sample discrimination and calibration}

Table~\ref{tab:design} summarizes out-of-sample predictive performance across the \NEvalPlays{} evaluation plays. Among scores constructed solely from level-level rating statistics and the viewer's estimated completion probability, the success-conditional score achieves the highest discrimination (AUC \AUCCond, versus \AUCAvg{} for the shrunk aggregate, \AUCAvgRaw{} for the direct aggregate, and \AUCFin{} for the finishers-only rate) and reduces log loss by \LLGain\% relative to the aggregate (bootstrap standard error \LLDiffCondSE\%). The two unconditioned benchmarks fail in opposite ability segments: for bottom-quintile ability players, who rarely complete difficult levels, the finishers-only rate $A_j$ performs worse than random guessing (AUC \QAUCFinLow), whereas for top-quintile ability players, $A_j$ outperforms the pooled aggregate (AUC \QAUCFinHigh{} versus \QAUCAvgHigh).

As expected, the precision of the success-conditional score scales with the length of the viewer's observed interaction history. Among players with at least 100 profile plays, conditioning on $p_{kj}$ reduces log loss by \ProfGainLarge\% relative to $L_j$; among cold-start players with fewer than 20 profile plays, whose completion probability rests on few observations, the two scores are within \ProfSmallCondAbs\% of each other. Blending the success-conditional score with the pooled aggregate via shrinkage weight $n/(n+\kappa)$ for profile size $n$ (with $\kappa=\BlendKappa$ tuned on the fit half of held-out players) eliminates cold-start noise, matching or outperforming the pooled aggregate on short histories (\ProfSmallBlendAbs\% lower log loss below 20 plays) while preserving the full gain on longer histories (\ProfLargeBlend\% reduction at 100+ plays).

\begin{table}[tp]
\caption{Forecasting held-out players' likes}
\label{tab:design}
\centering
\tablesize
\setlength{\tabcolsep}{3.5pt}
\resizebox{\ifdim\width>\textwidth\textwidth\else\width\fi}{!}{%
\begin{tabular}{lrrrrrr}
\toprule
& & & & Within- & \multicolumn{2}{c}{Calibration error (pp)} \\
\cmidrule(lr){6-7}
Forecast & AUC & Log loss & Brier & player AUC & 15 cells & 100 cells \\
\midrule
\multicolumn{7}{l}{\emph{Level statistics only}} \\
Aggregate like rate $L_j$, from shrunk parts & 0.568 & 0.3607 & 0.1034 & 0.554 & 2.15 & 2.38 \\
Aggregate like rate, computed directly & 0.566 & 0.3633 & 0.1038 & 0.546 & 2.24 & 2.45 \\
Finishers' like rate $A_j$ & 0.541 & 0.3889 & 0.1139 & 0.533 & 6.29 & 6.38 \\
\midrule
\multicolumn{7}{l}{\emph{Level statistics and the viewer's chance of success}} \\
Success-conditional score & 0.596 & 0.3560 & 0.1022 & 0.563 & 1.14 & 1.37 \\
Success-conditional, leaning on $L_j$ for short histories & 0.596 & 0.3559 & 0.1022 & 0.561 & 1.17 & 1.40 \\
\midrule
\multicolumn{7}{l}{\emph{Fitted on a separate half of held-out players}} \\
$L_j$ + viewer like propensity & 0.843 & 0.2712 & 0.0785 & 0.554 & 1.14 & 1.30 \\
Success-conditional + viewer like propensity & 0.842 & 0.2704 & 0.0782 & 0.563 & 1.01 & 1.09 \\
Flexible model with $L_j$ & 0.860 & 0.2556 & 0.0746 & 0.621 & 0.16 & 0.28 \\
Flexible model with $L_j$, $A_j$ and $B_j$ & 0.860 & 0.2551 & 0.0744 & 0.623 & 0.14 & 0.27 \\
\bottomrule
\end{tabular}%
}
\par\vspace{4pt}
\begin{minipage}{\textwidth}\tablesize
\textit{Notes.} Evaluation plays: the target plays of half of the held-out players (7,304,567 plays). Level statistics come from the other nine tenths of players and are shrunk toward the pooled rates. Each held-out player's plays are split at random into a profile, from which their ability, like propensity and latent tastes are computed, and targets, which are predicted. The viewer's chance of success comes from a grid of ability and the level's clear share fitted on the training players. Fitted models are estimated on the target plays of the other half of held-out players. Flexible models: gradient-boosted trees given the level's aggregate like rate, number of plays and clear share, the viewer's ability, like propensity, profile size, latent-factor score and chance of success; the last model also gets the level's like rates among finishers and non-finishers. Aggregate computed directly: likes divided by plays among training players, with 10 added plays at the pooled rate. Leaning on $L_j$: the success-conditional score blended with the aggregate, with weight $n/(n+\kappa)$ on a profile of $n$ plays and $\kappa$ chosen on the fit half. Within-player AUC: for each player who liked some but not all of their target levels (113,077 of 223,060 evaluation players), the probability that the forecast ranks a liked level above one the player did not like, averaged over players. Calibration error: the play-weighted mean absolute difference between the observed and the mean forecast like rate across cells of viewers and levels; 15 cells: ability fifth by difficulty group (hardest three tenths, middle four, easiest three); 100 cells: ability tenth by difficulty tenth.
\end{minipage}
\end{table}

\subsubsection{Error decomposition: Where composition conditioning helps and where it stops}

\begin{figure}[!htbp]
\centering
\includegraphics[width=\textwidth]{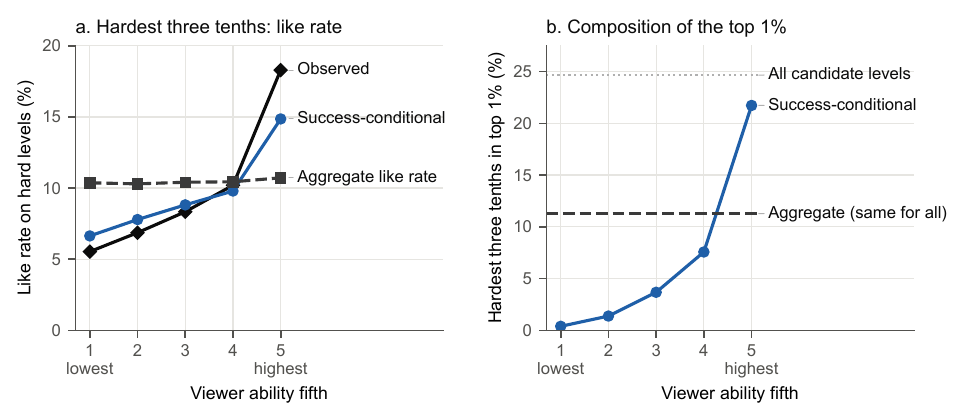}
\caption{Transporting the like rate. Panel~a: on the hardest three tenths of levels, the like rate of held-out players by fifth of ability, and the average forecast of the aggregate like rate $L_j$ and of the success-conditional score $p_{kj}A_j+(1-p_{kj})B_j$. Panel~b: share of the top 1\% of levels, ranked for a viewer at the median ability of each fifth by the success-conditional score, that come from the hardest three tenths; the aggregate gives every viewer the same list.}
\label{fig:design}
\end{figure}

Consistent with Proposition~\ref{prop:direction}, the unconditional aggregate systematically miscalibrates expectations across user ability tiers on challenging levels (Figure~\ref{fig:design}a). On the hardest three deciles of levels, held-out players in the lowest ability quintile complete the level \CalHardLowClear\% of the time and like it \CalHardLowObs\% of the time, whereas top-quintile players complete it \CalHardHighClear\% of the time and like it \CalHardHighObs\% of the time; the pooled aggregate predicts a nearly constant \CalHardLowAvg\% and \CalHardHighAvg\% for both groups. By contrast, the success-conditional score predicts \CalHardLowCond\% and \CalHardHighCond\%, reducing play-weighted mean absolute calibration error across the 15 ability-by-difficulty cells from \CalAvg{} to \CalCond{} percentage points---a reduction of \CalRedCond{} points (95\% bootstrap interval \CalRedCondLo{} to \CalRedCondHi; across 100 decile-by-decile cells, calibration error falls from \CalHAvg{} to \CalHCond{} points). While both scores exhibit similar overall reliability when binned by predicted value (\ECECond{} versus \ECEAvg{} percentage points across 20 score bins; Figure~\ref{fig:reliability}), conditioning on $p_{kj}$ substantially improves group-level calibration across heterogeneous viewers.

The cell-level error accounting in Table~\ref{tab:decomp} confirms the boundary condition formalized in Proposition~\ref{prop:correction}. Within every ability-by-difficulty cell, the pooled aggregate and the success-conditional score share an identical within-outcome residual $R_{kj}$ and differ solely in the outcome-composition term (the success term of Table~\ref{tab:decomp}, weighted by realized completion minus $s_j$ under the aggregate and by realized completion minus $p_{kj}$ under the conditional score). Because $p_{kj}$ is well calibrated to realized completion across cells, conditioning on $p_{kj}$ eliminates nearly the entire composition error. Where the composition term is large---on hard levels and for viewers in the upper or lower ability tiers---the error reduction is substantial; across the \DecompBetter{} of \DecompCells{} cells (\DecompPlaysBetter\% of plays) where the conditional score has lower absolute error, the mean composition adjustment $|p_{kj}-s_j||A_j-B_j|$ is \AbsCorrBetter{} percentage points and absolute error falls by \GainBetter{} points. In the remaining cells, where $p_{kj}\approx s_j$ or $A_j\approx B_j$, the mean adjustment is only \AbsCorrWorse{} points and within-outcome residuals dominate (increasing absolute error by \LossWorse{} points on average, as on easy levels where bottom-quintile viewers exhibit a positive taste residual of \CalEasyLowRes{} points and a negative composition term of \CalEasyLowSuccAvg{} points that largely cancel under the pooled aggregate).

Direct inspection of the within-outcome remainder $R_{kj}$ in Table~\ref{tab:port} evaluates how closely historical outcome-specific like rates transfer to held-out users. Across most ability-by-difficulty cells, the observed like rates of held-out finishers and non-finishers lie within two percentage points of historical $A_j$ and $B_j$. On the hardest levels, bottom-quintile finishers like the levels they beat \PortHardLowObs\% of the time compared with \PortHardLowA\% among historical finishers (and non-finishers \PortHardLowFailObs\% versus \PortHardLowB\%). Critically, no ability quintile of held-out finishers on hard levels exhibits a lower like rate than past finishers, refuting the concern that finishers' high ratings are an artifact of fan selection that fails to generalize to capable newcomers. The primary departure occurs in the opposite direction: top-quintile finishers on hard levels endorse them at an even higher rate than historical finishers (\PortHardHighObs\% versus \PortHardHighA\%, leaving a within-outcome residual of \CalHardHighRes{} points while the composition error is reduced to \CalHardHighSuccCond{} points), pointing to a taste premium for high-challenge mastery among expert players (on easy levels, by contrast, endorsement among finishers declines slightly from \PortEasyLowFinObs\% in the lowest ability quintile to \PortEasyHighFinObs\% in the highest).

\subsubsection{Implications for \texorpdfstring{top-$N$}{top-N} recommendation lists}

Conditioning on completion probability also reshapes which products a recommendation algorithm ranks at the top for different users (Figure~\ref{fig:design}b). Scoring all \NCandidates{} candidate levels with at least 50 training plays for a representative user at the median ability of each quintile, levels from the hardest three deciles (\HardShareAll\% of candidates) constitute a static \TopHardAvg\% of the top 1\% (\TopN{} levels) under the pooled aggregate $L_j$, and \TopHardFin\% under the unconditioned finishers' rate $A_j$ (the pooled share differs from the \TopOneHardRaw\% of Section~\ref{sec:gap} because candidates here require at least 50 training plays and the aggregate is assembled from shrunk rates). Under the success-conditional score, by contrast, the share of hard levels in the recommended top 1\% adapts smoothly to user capability, rising from \TopHardLow\% for bottom-quintile players to \TopHardHigh\% for top-quintile players.

Out-of-sample play records confirm that these personalized lists align better with realized user preferences. Among held-out top-quintile players, levels uniquely recommended by the success-conditional top-1\% list achieve a \TopOnlyCondHighLike\% like rate across \TopOnlyCondHighPlays{} plays, compared with \TopOnlyAvgHighLike\% across \TopOnlyAvgHighPlays{} plays on levels uniquely recommended by the aggregate top-1\% list (a within-player difference of \TopWithinHighDiff{} percentage points, standard error \TopWithinHighSE, across the \TopWithinHighN{} players who tried both). Symmetrically, among bottom-quintile players, levels uniquely selected by the success-conditional list achieve an \TopOnlyCondLowLike\% like rate versus \TopOnlyAvgLowLike\% for the aggregate list (a within-player gain of \TopWithinLowDiff{} percentage points, standard error \TopWithinLowSE, across \TopWithinLowN{} players).

\subsubsection{Robustness in full personalization models and within-player ranking}

Finally, separating level ratings by outcome continues to provide incremental decision-support value when embedded inside expressive personalization models and when ranking levels within a user's own play history. Incorporating user like propensity into a logistic specification raises baseline AUC to \AUCLrAvg, yet replacing $L_j$ with the success-conditional score still reduces log loss by \LLGainLr\% (standard error \LLDiffLrSE\%). In full gradient-boosted tree models that already condition on player ability, like propensity, profile length, $p_{kj}$, and SVD latent taste factors, supplying the outcome-separated level rates $A_j$ and $B_j$ alongside $L_j$ lowers out-of-sample log loss by an additional \LLGainGb\% (standard error \LLDiffGbSE\%; ranging from \SplitGbMin\% to \SplitGbMax\% across independent random splits in Table~\ref{tab:splits}) and increases within-player ranking AUC by \WDiffGb{} (standard error \WDiffGbSE). Without fitted user models, the success-conditional score also improves within-player level ranking across the \NWithinPlayersThree{} evaluation players with interior like rates (within-player AUC \WAUCCond{} versus \WAUCAvg, difference \WDiffCond, standard error \WDiffCondSE), with larger gains among players who sample across a wider difficulty range (\WSpreadHighCond{} versus \WSpreadHighAvg{} in the widest clear-share tercile, compared with \WSpreadLowCond{} versus \WSpreadLowAvg{} in the narrowest). Across all specifications, outcome-separated ratings extract transferable decision-support signal from telemetry that the platform already records.

\section{Discussion}
\label{sec:discussion}

\subsection{Theoretical implications}

This study contributes to three streams of information systems research. First, it extends the literature on self-selection and the information role of online ratings \citep{li2008,hu2017,gao2015,chen2021}. Existing models explain rating distortion through entry selection---who acquires a product, who chooses to report, and how early adopters' preferences diverge from those of later consumers. For products that require user execution and can be failed, our findings identify a distinct post-entry mechanism: realized consumption outcomes partition the rating audience into segments with sharply divergent evaluations. In Super Mario Maker 2, finishers of the hardest decile endorse levels at \RatioHardEasy{} times the rate of finishers of the easiest decile, whereas non-finishers endorse levels at uniformly low rates (\LikeFailMin\% to \LikeFailEasy\%). Because unconditional aggregation weights these segments by historical completion shares, the hardest levels---which receive the highest endorsement from finishers---rank lowest among the difficulty deciles. An aggregate rating therefore operates as a conditional forecast tailored to the outcome mix of past users. Equation~\eqref{eq:gapformula} establishes that this summary transfers accurately to a prospective user only when the user's completion probability matches the historical clear share (or when evaluations are invariant to completion) and when within-outcome preferences align. Consequently, correcting sample selection among past raters, ranking products at a standardized completion rate (Section~\ref{sec:gap}), and forecasting satisfaction for an individual user (Section~\ref{sec:design}) represent fundamentally distinct analytical problems.

Second, the study advances expectation--disconfirmation and system-evaluation theory \citep{bhattacherjee2001,ho2017,guan2023,sunada2026,jha2021,nam2020} by isolating how variation in experienced performance shapes expressed ratings within the same user and product. Whereas prior studies primarily examine shocks to pre-consumption expectations, our longitudinal comment analysis tracks within-person switches across completion states. Expressed verdicts warm substantially when a player's status flag switches from unbeaten to beaten and cool when a subsequent session reverts to unbeaten, while eventual finishers also exhibit warmer baseline evaluations prior to completion. Moreover, comparing likes and comments across difficulty levels reveals a notable asymmetry: cross-sectional likes diverge on difficult levels because finishers endorse challenging levels far more often, whereas within-person comment verdicts diverge on difficult levels because pre-completion frustration elevates complaints while post-completion complaints remain uniformly low across all difficulty tiers. The immediate cooling observed in reversed threads indicates that transient affective states and context-dependent reporting at the moment of evaluation play a central role alongside enduring valuation changes \citep{norton2012,mochon2012,baron1988,schwarz1983}.

Third, the study contributes to the design of rating interfaces and context-aware recommender systems \citep{adomavicius2005context,xu2026,bondi2025,qahrisaremi2025}. Whereas standard context-aware frameworks condition on pre-consumption attributes, task completion is an endogenous consumption outcome that must be predicted prior to choice. Decomposing the aggregate rating error into an outcome-composition term $D_{kj}$ and a within-outcome remainder $R_{kj}$ provides an explicit analytical boundary condition (Proposition~\ref{prop:correction}) that general arguments for rating disaggregation lack. Empirically, conditioning on predicted completion probabilities sharply reduces calibration error where $|D_{kj}|$ is large---on high-difficulty products and for users in the tails of the skill distribution---while offering no improvement where $|D_{kj}|$ is small or where taste residuals offset composition bias. Across most ability tiers, historical outcome-specific like rates transfer to held-out users within two percentage points, with a positive mastery premium emerging primarily among top-ability finishers on the hardest levels.

\subsection{Practical implications and design principles}

In design-science terms, these findings provide a validated improvement: a more effective decision-support design for informing users with aggregate ratings, paired with the boundary conditions governing its use \citep{hevner2004,gregor2013}. Four actionable design principles emerge for platforms hosting products that users can fail.

First, platforms should link evaluative ratings to behavioral completion telemetry and display outcome-separated summary statistics. Reporting metrics such as ``liked by \LikeClearHard\% of players who completed this level'' requires no personal history from the viewer, recovers the quality signal obscured by low completion rates, and enables prospective users to self-assess expected satisfaction based on their own perceived capability. Moreover, supplying outcome-separated rates as item features improves predictive accuracy even inside full gradient-boosted personalization models.

Second, where user interaction history is available, decision-support interfaces and ranking algorithms should condition displayed scores on the user's estimated completion probability ($p_{kj}A_j+(1-p_{kj})B_j$). This conditioning nearly halves group-level calibration error and substantially improves the relevance of top-$N$ recommendation lists for both low-ability and high-ability users. Third, rating systems should apply empirical shrinkage toward the pooled aggregate for cold-start users: blending the success-conditional score with $L_j$ via profile-size weighting $n/(n+\kappa)$ avoids estimation noise when user history is short while capturing the full gain as history accumulates. Fourth, because within-outcome preference heterogeneity ($R_{kj}$) persists even after removing outcome-composition bias, outcome conditioning should complement rather than replace taste-based collaborative filtering, as demonstrated in Section~\ref{sec:design}.

Two broader platform design implications warrant further investigation. First, because expressed verdicts shift sharply with the immediate completion context, the timing of rating elicitation prompts can systematically shift collected ratings: soliciting ratings immediately upon task completion or module mastery should yield substantially more favorable averages than soliciting feedback during interrupted or failed sessions. Second, when platforms allocate visibility and creator rewards according to raw like counts, high-difficulty content faces a structural penalty: the hardest decile of levels attracts \SharePlaysHard\% of recorded plays but receives only \ShareFinLikesHard\% of finisher likes because few players complete them. Relying on unadjusted endorsement counts therefore incentivizes creators to supply easier, widely completable content at the expense of challenging niche innovations.

\subsection{Boundary conditions}

Our analytical framework generalizes to digital environments characterized by four conditions: (1) user completion or task resolution is logged comparably across interactions; (2) users vary in their probability of success; (3) completion probabilities can be predicted from historical telemetry; and (4) outcome-contingent evaluations transfer across users. Interactive entertainment satisfies all four conditions directly. Online education platforms log course completion and assessment mastery, though partial auditing can still yield learning value, making completion a noisier boundary than in gaming. Digital fitness programs track workout adherence, while enterprise software and conversational AI assistants log task resolution, and users judge such assistants against what they expected of them \citep{grimes2021}; in these utilitarian domains, user failure may reflect product defects as well as user skill mismatch, meaning that non-finishers' evaluations carry diagnostic quality information that should be displayed alongside---rather than replaced by---finishers' ratings. Across all such settings, the decomposition in Equation~\eqref{eq:decomp} applies directly, while the magnitude of the outcome gap and the degree of cross-user transferability remain empirical quantities that platform operators can estimate from their own logs.

\subsection{Limitations and future research}

Several limitations of our empirical setting point to productive avenues for future research. First, our evidence is drawn from a single gaming platform and a February 2022 server snapshot in which complete player lists are available only for levels below the 1,000-player truncation cap (covering \ShareLevelsComplete\% of levels and \SharePlaysComplete\% of official plays). Replicating this decomposition across educational, fitness, and AI-assistant platforms---as well as on unconstrained logs covering superstar content---will establish how broadly the magnitude of the outcome gap generalizes.

Second, in the play table, completion and liking are recorded as cumulative indicators without timestamps, and the archive does not log interface exposure or the exact moment a like was submitted. Time-stamped like logs and experimental variation in rating prompts would directly trace how endorsement probabilities evolve at the moment of completion and how long post-completion warmth persists away from the session. Similarly, because our within-person analysis relies on users who post multiple reaction stamps, controlled field or laboratory experiments that independently manipulate task difficulty, completion feedback, and prior expectations could disentangle the exact cognitive and affective pathways linking task outcomes to evaluative expression.

Third, our out-of-sample evaluation in Section~\ref{sec:design} assesses offline prediction accuracy on levels that players endogenously chose to attempt, using random profile splits. Extending this evaluation to prospective real-time forecasting and conducting randomized field experiments that expose users to pooled, outcome-separated, or success-conditioned ratings will directly quantify how outcome-aware rating displays alter user search, persistence, and post-consumption satisfaction.

\section{Conclusion}
\label{sec:conclusion}

When digital products require user skill or effort and can end in failure, user evaluations depend fundamentally on whether the user succeeds. Across hundreds of millions of recorded plays in Super Mario Maker 2, players who complete a level endorse it at a substantially higher rate than players who fail, a divergence that widens sharply with product difficulty, and within the same individual, expressed verdicts warm and cool as completion status changes. Because unconditional rating averages weight these divergent evaluations by the historical completion share, pooled ratings penalize challenging products in catalog rankings and miscalibrate expectations for prospective users whose skill departs from the past audience. Disaggregating ratings by completion outcome and conditioning forecasts on user completion probabilities removes this composition bias, while remaining taste variation defines the boundary where outcome conditioning must be paired with preference personalization. For products subject to failure, effective rating decision support requires moving beyond asking how many past users endorsed an item to asking how users who achieved the same outcome evaluated it.

\section*{Data Availability}
The data are public \citep{tgr2022}. Appendix~\ref{app:license} lists each dataset with its link and license and states the terms under which they were used.

\bibliographystyle{plainnat}
\bibliography{references}

\clearpage
\appendix
\counterwithin{table}{section}
\counterwithin{figure}{section}
\renewcommand{\theHtable}{appendix.\Alph{section}.\arabic{table}}
\renewcommand{\theHfigure}{appendix.\Alph{section}.\arabic{figure}}
\makeatletter
\renewcommand{\@seccntformat}[1]{\ifnum\pdfstrcmp{#1}{section}=0 \appendixname~\csname the#1\endcsname.\quad\else\csname the#1\endcsname\quad\fi}
\makeatother
\section{Data Sources and Licenses}
\label{app:license}

All data in this study come from four public datasets released on Hugging Face by TheGreatRambler \citeyearpar{tgr2022}. We obtained the datasets from this public release and did not collect any records from Nintendo's servers ourselves. Table~\ref{tab:datasets} lists each dataset with its link and license, and Appendix~\ref{app:data} describes the information we use from each. All four are distributed under the Creative Commons Attribution-NonCommercial-ShareAlike 4.0 International license (CC BY-NC-SA 4.0; \url{https://creativecommons.org/licenses/by-nc-sa/4.0/}), and the documentation for the release is at \url{https://tgrcode.com/posts/mario_maker_2_datasets}.

We used the data in strict accordance with these licenses. The data were used for non-commercial academic research only, and the source is credited wherever the data are used. All rights in the data, including the right to grant permission for their use, remain with the original data provider and with the holders of rights in the underlying content; this paper claims no rights in the data. We do not redistribute the data or any part of it: the paper reports only aggregate results of our own analyses and contains no player names or identifiers, individual comments, or game assets such as level files. Readers who wish to use the data should obtain them from the original source and follow its license. Super Mario Maker 2 and Nintendo Switch are trademarks of Nintendo; this research is not affiliated with or endorsed by Nintendo.

\begin{table}[!htbp]
\caption{Datasets used in this study}
\label{tab:datasets}
\centering
\tablesize
\resizebox{\ifdim\width>\textwidth\textwidth\else\width\fi}{!}{%
\begin{tabular}{@{}lll@{}}
\toprule
Dataset & Link & License \\
\midrule
mm2\_level & \href{https://huggingface.co/datasets/TheGreatRambler/mm2_level}{\nolinkurl{huggingface.co/datasets/TheGreatRambler/mm2_level}} & CC BY-NC-SA 4.0 \\
mm2\_level\_played & \href{https://huggingface.co/datasets/TheGreatRambler/mm2_level_played}{\nolinkurl{huggingface.co/datasets/TheGreatRambler/mm2_level_played}} & CC BY-NC-SA 4.0 \\
mm2\_level\_comments & \href{https://huggingface.co/datasets/TheGreatRambler/mm2_level_comments}{\nolinkurl{huggingface.co/datasets/TheGreatRambler/mm2_level_comments}} & CC BY-NC-SA 4.0 \\
mm2\_user & \href{https://huggingface.co/datasets/TheGreatRambler/mm2_user}{\nolinkurl{huggingface.co/datasets/TheGreatRambler/mm2_user}} & CC BY-NC-SA 4.0 \\
\bottomrule
\end{tabular}%
}
\end{table}

\FloatBarrier

\section{Data Construction}
\label{app:data}

Its provider collected the release \citep{tgr2022} from Nintendo's servers in February 2022 through the game's online interface. We use four of its tables: the levels, with their official counts of plays, attempts, clears, likes and boos, difficulty label, style, maker and clear conditions; the players listed for each level, with indicators for beating it and liking it; the comments; and the player profiles. Binary columns, such as level files, drawings and avatar images, were not downloaded.

Each of a level's player lists holds at most about 1,000 players, so we keep levels whose official numbers of players, clears and likes are all below 1,000. These are \ShareLevelsComplete\% of levels and carry \SharePlaysComplete\% of official plays. On the sampled levels with at least \MinPlayers{} players, the number of recorded likers equals the official like count exactly for \LikeListExact\% of levels (\LikeExactHard\% in the hardest tenth and at least \LikeExactMin\% in every tenth). Across levels, the recorded and official counts correlate \LikeListCorr{} for likes, \ClearListCorr{} for clears and \PlayListCorr{} for players. Recorded finishers match the official clear count in the median level of the hardest tenth (median ratio \ClearMedHard) and fall short of it on easy levels (median ratio \ClearMedEasy), as they would if the official count included repeat clears. The official player count also includes players met only in multiplayer modes. To make sure that these discrepancies do not drive the results, we define a count-concordant subset: levels whose recorded likers equal the official like count exactly and whose recorded finishers are within 10\% of the official clear count. It holds \VerLevels{} levels (\VerShare\% of the sample and \VerPlays\% of plays). On it, finishers of the hardest tenth like the level \VerHardClear\% of the time and non-finishers \VerHardFail\%; on the easiest tenth, the rates are \VerEasyClear\% and \VerEasyFail\% (Table~\ref{tab:robust}).

The play table comes in 77 files of equal size that hold whole levels in order of level identifier, which follows upload time. We use files 0, 3, \ldots, 75, which cover 26 windows of uploads, each a few days to a few weeks long, spread from June 2019 to December 2021. A level's records are contiguous, so only the first and last level of a file can be split across two files, and we drop these \NEdge{} levels. We keep plays on complete-record levels and use levels with at least \MinPlayers{} recorded players. Fixed-effects and within-player models use every play of a random quarter of players, drawn by a hash of the player identifier. The fixed-effects estimates come from alternating projections, iterated until the largest remaining player or level mean of the residualized regressor is below $10^{-9}$.

Tenths of difficulty are defined once, over the \NLevelsBase{} complete-record levels with at least \MinPlayers{} players, by the official clear rate (clears divided by attempts). The game's own label tracks the clear rate: the median clear rate is \LabelEasyCR\% for levels labeled Easy, \LabelNormalCR\% for Normal, \LabelExpertCR\% for Expert and \LabelSuperCR\% for Super expert.

Each comment's identifier begins with its creation time, written to the microsecond; we keep it to the second and order a person's comments on a level by it. The comment table also has a time field, but it takes a single value for all comments on a level. We keep comments on levels with fewer than 1,000 comments, where the list is complete, and drop makers' comments on their own levels.

Table~\ref{tab:comments} summarizes the comment threads that Section~\ref{sec:flip} draws on. Its upper panel classifies every thread by the sequence of its flags and, for the threads whose author appears in the play sample, reports how often the author is recorded as having beaten the level and as liking it. Agreement with the play records is high wherever a thread contains a comment flagged as beaten: \FlagValBeaten\% of the authors of all-beaten threads, \FlagValForward\% of forward threads and \FlagValReverse\% of reversed threads are recorded finishers. It is low for threads that are never flagged as beaten (\FlagValUnbeaten\%), as expected if many of those people had not beaten the level when they commented. Like status follows the same division. About two-thirds of the authors of all-beaten and forward threads had liked the level by the data collection (\ThreadLikeBeaten\% and \ThreadLikeForward\%), against \ThreadLikeUnbeaten\% of the authors of threads never flagged as beaten. The share is highest, \ThreadLikeReverse\%, among the authors of reversed threads, nearly all of whom had beaten the level. The \NMixed{} threads whose flag switches more than once are too few to analyze and are not used. The lower panel gives the time between the two comments of each kind of pair. Forward pairs are typically written about \IntervalMedianMin{} minutes apart, and the placebo pairs within a minute (medians of \IntervalBBMedianMin{} and \IntervalAAMedianMin{} minutes). Reversed pairs are spread more widely, with a median of \IntervalRevMedianMin{} minutes and a long tail in which the longest tenth are more than \IntervalRevPNinetyDays{} days apart.

\begin{table}[!htbp]
\caption{Comment threads: flag sequences, agreement with the play records, and time between paired comments}
\label{tab:comments}
\centering
\tablesize
\begin{tabular}{lrrrr}
\toprule
& & \multicolumn{3}{c}{Linked to the play records} \\
\cmidrule(lr){3-5}
Flag sequence in the thread & Threads & Threads & Recorded as finisher (\%) & Like status (\%) \\
\midrule
All comments flagged beaten & 16,005,766 & 4,189,828 & 97.3 & 64.9 \\
All comments flagged not beaten & 8,199,759 & 1,816,328 & 37.1 & 34.5 \\
Forward: not beaten, then beaten & 346,838 & 77,570 & 98.5 & 63.5 \\
Reversed: beaten, then not beaten & 93,936 & 21,005 & 99.2 & 81.1 \\
Switches more than once & 329 & 51 & 100.0 & 82.4 \\
\bottomrule
\end{tabular}
\par\vspace{8pt}
\begin{tabular}{lrrrrr}
\toprule
& \multicolumn{5}{c}{Minutes between the two comments of a pair} \\
\cmidrule(lr){2-6}
Stamp pairs & 10th pct. & 25th pct. & Median & 75th pct. & 90th pct. \\
\midrule
Forward & 0.7 & 1.1 & 2.1 & 5.0 & 66.8 \\
Reversed & 0.5 & 1.1 & 32.7 & 7,854 & 75,942 \\
Placebo: not beaten, twice & 0.2 & 0.3 & 0.6 & 1.8 & 5.6 \\
Placebo: beaten, twice & 0.1 & 0.2 & 0.2 & 0.4 & 5.5 \\
\bottomrule
\end{tabular}
\par\vspace{4pt}
\begin{minipage}{\textwidth}\tablesize
\textit{Notes.} Threads on levels with fewer than 1,000 comments. Linked: threads on levels in the play sample whose author appears in the level's play records. Like status: share of linked authors recorded as liking the level at the data collection. Stamp pairs: the pairs of Section~\ref{sec:flip} (Table~\ref{tab:flip}).
\end{minipage}
\end{table}

\FloatBarrier

\section{Robustness of the Outcome Gap and the Standardized Ranking}
\label{app:robust}

Table~\ref{tab:robust} reports the like rates of finishers and non-finishers on the hardest and easiest tenth of levels within subsets of plays: by upload year, game style, popularity of the level, experience of the player, levels without extra clear conditions, and the count-concordant subset. The cutoffs for the two tenths are the same throughout, so each row tests whether the main contrast holds across distinct slices of the catalog and player population. Across all subsets, the gap between finishers and non-finishers on the hardest tenth ranges from \RobHardGapMin{} percentage points, on the least popular levels, where all like rates are lower, to \RobHardGapMax{} points, among the least experienced players. On the easiest tenth it never exceeds \RobEasyGapMax{} points.

\begin{table}[!htbp]
\caption{The outcome gap in subsets}
\label{tab:robust}
\centering
\tablesize
\begin{tabular}{lrrrrrrr}
\toprule
& \multicolumn{3}{c}{Hardest tenth: like rate (\%)} & \multicolumn{3}{c}{Easiest tenth: like rate (\%)} & \\
\cmidrule(lr){2-4}\cmidrule(lr){5-7}
Subset & Beat it & Did not & Gap (pp) & Beat it & Did not & Gap (pp) & Plays \\
\midrule
All plays & 52.3 & 5.8 & +46.5 & 12.4 & 11.3 & +1.1 & 66,224,688 \\
\midrule
Uploaded 2019 & 49.6 & 4.8 & +44.8 & 10.3 & 6.8 & +3.5 & 28,167,237 \\
Uploaded 2020 & 53.7 & 6.3 & +47.4 & 12.5 & 11.4 & +1.1 & 25,792,112 \\
Uploaded 2021 & 56.1 & 7.9 & +48.3 & 16.6 & 14.0 & +2.6 & 12,265,339 \\
\midrule
Super Mario Bros. & 59.6 & 6.8 & +52.8 & 13.6 & 11.2 & +2.4 & 9,843,485 \\
Super Mario Bros. 3 & 60.6 & 6.0 & +54.6 & 12.4 & 10.5 & +1.9 & 5,037,976 \\
Super Mario World & 57.8 & 5.8 & +52.1 & 12.7 & 10.7 & +2.0 & 12,817,285 \\
New Super Mario Bros. U & 42.3 & 5.6 & +36.6 & 11.9 & 10.8 & +1.1 & 18,908,283 \\
Super Mario 3D World & 47.6 & 5.4 & +42.2 & 12.2 & 11.9 & +0.3 & 19,617,659 \\
\midrule
Low-popularity levels & 36.7 & 3.5 & +33.2 & 8.6 & 7.0 & +1.6 & 6,548,840 \\
Mid-popularity levels & 43.8 & 4.5 & +39.3 & 10.3 & 9.1 & +1.1 & 13,857,360 \\
High-popularity levels & 57.9 & 7.1 & +50.9 & 13.2 & 12.1 & +1.1 & 45,818,488 \\
\midrule
Low-experience players & 65.6 & 9.5 & +56.0 & 18.8 & 13.9 & +4.9 & 676,064 \\
Mid-experience players & 57.3 & 7.0 & +50.2 & 15.7 & 14.3 & +1.4 & 5,105,009 \\
High-experience players & 52.0 & 5.7 & +46.3 & 12.0 & 10.8 & +1.2 & 60,425,163 \\
\midrule
No extra clear condition & 51.8 & 5.8 & +46.1 & 12.4 & 11.3 & +1.1 & 56,345,313 \\
Count-concordant levels & 51.7 & 5.7 & +46.0 & 10.8 & 9.3 & +1.5 & 35,856,806 \\
\bottomrule
\end{tabular}
\par\vspace{4pt}
\begin{minipage}{\textwidth}\tablesize
\textit{Notes.} Hardest and easiest tenth of levels by the official clear rate (the same cutoffs throughout). Popularity: terciles of recorded players per level. Experience: terciles of the player's lifetime courses played. Extra clear condition: levels whose maker added a condition for clearing (for example, collect all coins). Count-concordant levels: levels whose recorded likers equal the official like count exactly and whose recorded finishers are within 10\% of the official clear count.
\end{minipage}
\end{table}

\FloatBarrier

Table~\ref{tab:label} replaces the clear rate with the difficulty label that the game shows to every player, which does not depend on how we construct tenths. The same pattern appears. Finishers' like rate rises at every step of the label, from \LabelEasyFin\% for levels labeled Easy to \LabelSuperFin\% for levels labeled Super expert. Non-finishers like levels of every label at low rates (\LabelEasyFail\% for Easy and \LabelSuperFail\% for Super expert). Because only \LabelSuperClear\% of the players of Super expert levels beat them, against \LabelEasyClear\% for Easy levels, the aggregate like rate is nearly the same for the two labels (\LabelSuperAll\% and \LabelEasyAll\%) and varies little across all four.

\begin{table}[!htbp]
\caption{Like rates by the game's own difficulty label}
\label{tab:label}
\centering
\tablesize
\resizebox{\ifdim\width>\textwidth\textwidth\else\width\fi}{!}{%
\begin{tabular}{lrrrrr}
\toprule
Label shown in the game & Plays & Beat it (\%) & Like rate, beat it (\%) & Like rate, did not (\%) & Like rate, all (\%) \\
\midrule
Easy & 131,178,204 & 87.7 & 12.6 & 5.9 & 11.8 \\
Normal & 97,496,924 & 59.1 & 18.3 & 4.7 & 12.7 \\
Expert & 39,165,038 & 28.2 & 29.5 & 4.0 & 11.2 \\
Super expert & 22,497,415 & 9.4 & 57.5 & 6.2 & 11.0 \\
\bottomrule
\end{tabular}%
}
\end{table}

\FloatBarrier

Table~\ref{tab:std} varies the choices behind the standardized ranking of Section~\ref{sec:gap}. The rows change whether the like rates are shrunk, require a minimum number of finishers and non-finishers, and move the common clear share to its lower or upper quartile. In every shrunk variant, the hardest tenth sits at or below the \StdRawPRMax{} percentile under the aggregate ranking and at or above the \StdHardPRMin{} under the standardized one. The top of the ranking changes in the same way. The hardest three tenths supply only \StdAggThreeMin\% to \StdAggThreeMax\% of the aggregate top 1\% in every variant, but at least \StdHardThreeMin\% of the standardized top 1\% in every shrunk variant. Without shrinkage that share is almost complete, but the median selected level then has only \UnshrunkFinTop{} recorded finisher, which is why the main analysis uses shrunk rates. The notes to the table also report the split-sample check described in Section~\ref{sec:gap}.

\begin{table}[!htbp]
\caption{The standardized ranking under alternative choices}
\label{tab:std}
\centering
\tablesize
\setlength{\tabcolsep}{3pt}
\begin{tabularx}{\textwidth}{>{\raggedright\arraybackslash}Xrrrrrr}
\toprule
& & \multicolumn{2}{c}{Hardest tenth: percentile} & \multicolumn{2}{c}{Top 1\% from hardest 3 tenths (\%)} & Median \\
\cmidrule(lr){3-4}\cmidrule(lr){5-6}
Ranking & Levels & Aggregate & Standardized & Aggregate & Standardized & finishers \\
\midrule
Main: shrunk rates, median clear share & 4,305,223 & 38 & 78 & 18 & 93 & 27 \\
Unshrunk rates, levels with both groups & 4,156,185 & 39 & 76 & 18 & 100 & 1 \\
Shrunk, $\geq$5 finishers and $\geq$5 non-finishers & 3,277,121 & 52 & 86 & 18 & 94 & 28 \\
Shrunk, $\geq$10 finishers and $\geq$10 non-finishers & 2,167,615 & 62 & 91 & 19 & 95 & 31 \\
Shrunk, clear share at the lower quartile (35\%) & 4,305,223 & 38 & 77 & 18 & 91 & 27 \\
Shrunk, clear share at the upper quartile (85\%) & 4,305,223 & 38 & 78 & 18 & 93 & 27 \\
\bottomrule
\end{tabularx}
\par\vspace{4pt}
\begin{minipage}{\textwidth}\tablesize
\textit{Notes.} Standardized: each level's like rate recomputed at a common clear share with its own like rates among finishers and non-finishers. Shrunk rates add the pooled rate with a prior strength estimated by the method of moments (13.2 pseudo-finishers at 15.7\% and 108 pseudo-non-finishers at 5.0\%). Median finishers: median number of recorded finishers among the levels in the standardized top 1\%. With the shrunk rates at each level's own clear share, the hardest tenth's mean percentile is 16, so the standardized ranking's rise does not come from the shrinkage. Split-sample check: levels ranked with one random half of the players and measured with the other half; the standardized top 1\% is liked by 48.7\% of its finishers in the other half (aggregate top 1\%: 27.3\%), and 93\% of it is again in the top tenth of the standardized ranking computed from the other half (aggregate top 1\%: 31\%); averages over the two directions.
\end{minipage}
\end{table}

\FloatBarrier

\section{Reaction Stamps under Each Flag}
\label{app:stamps}

Table~\ref{tab:stamps} lists all twelve stamps in the forward pairs of Section~\ref{sec:flip}, before and after the flag switches to beaten. Four stamps praise the level (\emph{Nice!}, \emph{Good stuff!}, \emph{Wow!} and \emph{Cool idea!}) and one complains about it (\emph{Seriously?!}); we call the other seven situational, because they describe the play rather than judge the level. The stamps that describe struggle lose the most ground: \emph{Seriously?!} falls from \StampSeriouslyBefore\% to \StampSeriouslyAfter\% and \emph{So tough\ldots} from \StampToughBefore\% to \StampToughAfter\%, and \emph{How?!}, \emph{Be careful!} and \emph{So close!} also become rare. \emph{Beat it!} gains the most, from \StampBeatBefore\% to \StampBeatAfter\%, followed by \emph{Good stuff!}, from \StampGoodBefore\% to \StampGoodAfter\%, and each of the four praise stamps is used more often after the switch than before.

\begin{table}[!htbp]
\caption{Reaction stamps before and after the flag switches to beaten, forward pairs}
\label{tab:stamps}
\centering
\tablesize
\begin{tabular}{lrrr}
\toprule
Stamp & Before (\%) & After (\%) & Change (pp) \\
\midrule
\emph{Seriously?!} & 15.7 & 4.5 & $-$11.2 \\
\emph{So tough\ldots} & 14.1 & 5.3 & $-$8.9 \\
\emph{How?!} & 10.1 & 2.6 & $-$7.5 \\
\emph{Be careful!} & 9.5 & 3.3 & $-$6.3 \\
\emph{Cool idea!} & 9.4 & 11.2 & +1.8 \\
\emph{EASY} & 8.2 & 12.4 & +4.3 \\
\emph{Wow!} & 7.0 & 10.4 & +3.4 \\
\emph{So close!} & 6.9 & 1.3 & $-$5.5 \\
\emph{Nice!} & 6.1 & 10.0 & +4.0 \\
\emph{Good stuff!} & 5.5 & 13.5 & +8.0 \\
\emph{SPEEDRUN!} & 3.9 & 4.2 & +0.2 \\
\emph{Beat it!} & 3.5 & 21.2 & +17.8 \\
\bottomrule
\end{tabular}
\par\vspace{4pt}
\begin{minipage}{0.7\textwidth}\tablesize
\textit{Notes.} Same-person, same-level pairs of stamp comments in forward threads (79,563 pairs).
\end{minipage}
\end{table}

\FloatBarrier

Table~\ref{tab:transition} shows how the verdict of the second stamp depends on the verdict of the first, so that each comparison is among people who started from the same verdict. In forward pairs, a first stamp of praise is followed by praise \TrPraisePraiseBA\% of the time, against \TrPraisePraiseBB\% in placebo pairs that stay flagged as not beaten. A first complaint is followed by praise \TrCompPraiseBA\% of the time, against \TrCompPraiseBB\%. Reversed pairs show the mirror image. A first stamp of praise, flagged as beaten, is followed by praise only \TrPraisePraiseRev\% of the time when the second comment is flagged as not beaten, against \TrPraisePraiseAA\% in placebo pairs that stay flagged as beaten. A first complaint is repeated \TrCompCompRev\% of the time, against \TrCompCompAA\%.

\begin{table}[!htbp]
\caption{Transitions between verdicts: second stamp by first stamp}
\label{tab:transition}
\centering
\tablesize
\begin{tabular}{lrrrrrr}
\toprule
& \multicolumn{3}{c}{Forward} & \multicolumn{3}{c}{Placebo: not beaten, twice} \\
\cmidrule(lr){2-4}\cmidrule(lr){5-7}
First stamp & Praise & Complaint & Situational & Praise & Complaint & Situational \\
\midrule
Praise & 68.3 & 1.2 & 30.6 & 50.6 & 8.4 & 41.0 \\
Complaint & 31.5 & 13.4 & 55.1 & 7.2 & 36.9 & 55.9 \\
Situational & 37.5 & 3.7 & 58.9 & 13.7 & 19.2 & 67.1 \\
\midrule
& \multicolumn{3}{c}{Reversed} & \multicolumn{3}{c}{Placebo: beaten, twice} \\
\cmidrule(lr){2-4}\cmidrule(lr){5-7}
Praise & 48.6 & 9.6 & 41.7 & 66.4 & 1.6 & 32.0 \\
Complaint & 10.5 & 51.5 & 38.0 & 21.2 & 25.4 & 53.3 \\
Situational & 19.5 & 12.1 & 68.5 & 35.6 & 4.5 & 59.9 \\
\bottomrule
\end{tabular}
\par\vspace{4pt}
\begin{minipage}{\textwidth}\tablesize
\textit{Notes.} Share of second stamps (\%, rows sum to 100) by the verdict of the first stamp. Praise: \emph{Nice!}, \emph{Good stuff!}, \emph{Wow!} or \emph{Cool idea!}; complaint: \emph{Seriously?!}; situational: the seven other stamps, which describe the play rather than judge the level. Forward: first comment flagged as not beaten, second flagged as beaten. Reversed: first comment flagged as beaten, second flagged as not beaten.
\end{minipage}
\end{table}

\FloatBarrier

Table~\ref{tab:interval} splits the switching pairs by the time between the two comments and adds pairs of adjacent comments across the switch. Forward pairs warm and reversed pairs cool in every interval. For forward pairs, praise changes by +\LtOneFwdPraise{}, \IntFwdMidPraise{} and \IntFwdLongPraise{} points for comments less than a minute apart, one to five minutes apart and further apart, and complaints change by $-$\LtOneFwdComplaintAbs{}, \IntFwdMidComplaint{} and \IntFwdLongComplaint{} points. For reversed pairs, praise changes by $-$\LtOneRevPraiseAbs{}, \IntRevMidPraise{} and \IntRevLongPraise{} points, and complaints by +\LtOneRevComplaint{}, \IntRevMidComplaint{} and \IntRevLongComplaint{}. In forward pairs, the change in praise hardly depends on the interval; in reversed pairs, both changes are largest when the comments are furthest apart. Comparing the last comment before the switch with the first after it changes praise by \AdjPraise{} points in forward threads and \RevAdjPraise{} points in reversed threads, almost exactly the change between first comments in Table~\ref{tab:flip}.

\begin{table}[!htbp]
\caption{Switching pairs by the time between the two comments, and adjacent pairs}
\label{tab:interval}
\centering
\tablesize
\setlength{\tabcolsep}{4pt}
\resizebox{\ifdim\width>\textwidth\textwidth\else\width\fi}{!}{%
\begin{tabular}{lrrrrrrr}
\toprule
& & \multicolumn{3}{c}{Praise stamps (\%)} & \multicolumn{3}{c}{Complaint stamp (\%)} \\
\cmidrule(lr){3-5}\cmidrule(lr){6-8}
& Pairs & First & Second & Change & First & Second & Change \\
\midrule
\multicolumn{8}{l}{\emph{Forward pairs}} \\
\quad Under 1 minute & 16,257 & 33.9 & 50.4 & +16.5 (2.37) & 9.3 & 4.4 & $-$4.9 (0.61) \\
\quad 1 to 5 minutes & 43,546 & 27.8 & 45.6 & +17.9 (0.34) & 17.6 & 4.6 & $-$13.0 (0.27) \\
\quad 5 minutes or more & 19,760 & 24.0 & 39.9 & +15.9 (0.44) & 16.8 & 4.2 & $-$12.6 (0.32) \\
\quad Adjacent comments across the switch & 79,561 & 28.1 & 45.2 & +17.1 (0.62) & 15.7 & 4.5 & $-$11.2 (0.39) \\
\multicolumn{8}{l}{\emph{Reversed pairs}} \\
\quad Under 1 minute & 3,003 & 38.4 & 29.6 & $-$8.8 (1.01) & 5.1 & 9.9 & +4.8 (0.54) \\
\quad 1 to 5 minutes & 2,775 & 44.8 & 30.7 & $-$14.2 (1.09) & 4.1 & 12.2 & +8.1 (0.66) \\
\quad 5 minutes or more & 7,378 & 52.0 & 35.2 & $-$16.9 (0.72) & 3.5 & 13.6 & +10.1 (0.43) \\
\quad Adjacent comments across the switch & 13,152 & 47.4 & 33.0 & $-$14.4 (0.54) & 4.0 & 12.5 & +8.5 (0.31) \\
\bottomrule
\end{tabular}%
}
\par\vspace{4pt}
\begin{minipage}{\textwidth}\tablesize
\textit{Notes.} Forward: first comment flagged as not beaten, then first flagged as beaten. Reversed: first comment flagged as beaten, then first later comment flagged as not beaten. Adjacent: the last comment before the switch and the first after it. Changes in percentage points; standard errors clustered by person.
\end{minipage}
\end{table}

\FloatBarrier

\section{Forecasting Protocol, Calibration and Transfer}
\label{app:calib}

This appendix describes the forecasting protocol of Section~\ref{sec:design} and then the tables and figure behind its results on calibration and transfer. Held-out players are a random tenth of players, drawn by a hash of the player identifier, and each held-out player's plays are split into a profile and targets by a hash of the player and level identifiers. Level statistics come from the other players' plays. Each level's finisher and non-finisher like rates and its clear share are shrunk toward the pooled rates, with prior strengths estimated by the method of moments. The priors are \SThreePriorKA{} pseudo-finishers at \SThreePriorMuA\%, \SThreePriorKB{} pseudo-non-finishers at \SThreePriorMuB\%, and \SThreePriorKS{} pseudo-players at the pooled clear share. The aggregate is assembled from them by Equation~\eqref{eq:decomp}. A viewer's ability is the mean over profile plays of beating the level minus its clear share, and like propensity is the mean of liking it minus its aggregate rate, each with five added plays at zero. The chance of success is the clear share of training players in a 20-by-20 grid of ability and level clear share, with cell boundaries at quantiles over training players and levels. Training players' ability is computed without the play being described.

The latent-factor score comes from a 32-factor truncated singular value decomposition (randomized, with four power iterations) of the like residuals of a random third of training players (\NCFPlayers{} players and \NCFPlays{} plays). A held-out player's factors are the sum of the factors of their profile levels, weighted by their like residuals. Fitted models use a random sample of at most four million target plays from the fit half. The logistic regressions are essentially unpenalized, and the gradient-boosted trees use at most 400 iterations, a learning rate of 0.1, 63 leaves and early stopping on a 10\% validation split (\GBIterBase{} and \GBIterFull{} iterations were used). The blending weight for short histories is chosen on the same sample from $\kappa\in\{0,2,5,10,20,50,100\}$, and the chosen value is \BlendKappa. All random draws use fixed seeds. Accuracy is measured on the targets of the evaluation half, while the list comparisons in Section~\ref{sec:design} use the targets of all held-out players, because those rules are not fitted.

Table~\ref{tab:calib} reports, for each fifth of viewer ability and each difficulty group, the observed like rate of held-out players and the average forecast of three models. On the hardest three tenths, the aggregate barely varies with ability, between \CalHardLowAvg\% and \CalHardHighAvg\%, because it ignores who is looking. The observed rate rises from \CalHardLowObs\% for the least able viewers to \CalHardHighObs\% for the most able. The success-conditional score follows most of that range (\CalHardLowCond\% to \CalHardHighCond\%), and the flexible model, which also knows each viewer's like propensity and tastes, follows almost all of it (\CalHardLowGb\% to \CalHardHighGb\%). The middle four tenths show the same pattern on a smaller scale. The aggregate forecasts \CalMidLowAvg\% for the least able viewers, who like these levels \CalMidLowObs\% of the time, and \CalMidHighAvg\% for the most able, who like them \CalMidHighObs\% of the time. The success-conditional score forecasts \CalMidLowCond\% and \CalMidHighCond\%. On easy levels, where most viewers succeed, the three forecasts stay within about two points of the observed rates.

\begin{table}[!htbp]
\caption{Observed and forecast like rates by viewer ability and level difficulty}
\label{tab:calib}
\centering
\tablesize
\begin{tabular}{lrrrrrr}
\toprule
& & & \multicolumn{4}{c}{Like rate (\%)} \\
\cmidrule(lr){4-7}
& Plays & Beat it (\%) & Observed & Aggregate & Conditional & Flexible \\
\midrule
\multicolumn{7}{l}{\emph{Hardest three tenths}} \\
\quad Ability fifth 1 (lowest) & 398,016 & 7.8 & 5.5 & 10.4 & 6.6 & 5.7 \\
\quad Ability fifth 2 & 429,884 & 13.4 & 6.9 & 10.3 & 7.8 & 7.1 \\
\quad Ability fifth 3 & 214,444 & 18.2 & 8.3 & 10.4 & 8.8 & 8.5 \\
\quad Ability fifth 4 & 301,299 & 22.8 & 10.2 & 10.4 & 9.8 & 10.3 \\
\quad Ability fifth 5 (highest) & 651,955 & 46.0 & 18.3 & 10.7 & 14.9 & 18.7 \\
\multicolumn{7}{l}{\emph{Middle four tenths}} \\
\quad Ability fifth 1 (lowest) & 559,551 & 41.4 & 10.2 & 12.8 & 9.8 & 10.1 \\
\quad Ability fifth 2 & 524,799 & 59.0 & 11.1 & 12.8 & 11.8 & 11.1 \\
\quad Ability fifth 3 & 279,862 & 66.3 & 12.0 & 12.9 & 12.8 & 11.9 \\
\quad Ability fifth 4 & 423,121 & 72.9 & 11.8 & 12.7 & 13.5 & 11.9 \\
\quad Ability fifth 5 (highest) & 779,958 & 84.7 & 15.2 & 12.7 & 15.2 & 15.2 \\
\multicolumn{7}{l}{\emph{Easiest three tenths}} \\
\quad Ability fifth 1 (lowest) & 603,207 & 76.0 & 12.9 & 12.6 & 11.4 & 12.7 \\
\quad Ability fifth 2 & 571,481 & 89.7 & 12.7 & 12.4 & 12.3 & 12.6 \\
\quad Ability fifth 3 & 322,294 & 92.5 & 11.5 & 12.4 & 12.6 & 11.5 \\
\quad Ability fifth 4 & 528,760 & 95.2 & 10.4 & 12.2 & 12.6 & 10.6 \\
\quad Ability fifth 5 (highest) & 715,936 & 97.6 & 11.6 & 12.2 & 12.9 & 11.9 \\
\bottomrule
\end{tabular}
\par\vspace{4pt}
\begin{minipage}{\textwidth}\tablesize
\textit{Notes.} Evaluation plays of Section~\ref{sec:design}. Ability fifths are fifths of held-out players, one record per player, by ability computed from their profile plays. Forecasts are averaged over the plays in each cell. Aggregate: $L_j$; conditional: the success-conditional score; flexible: the gradient-boosted model with outcome-separated like rates (Table~\ref{tab:design}).
\end{minipage}
\end{table}

\FloatBarrier

\begin{figure}[!htbp]
\centering
\includegraphics[width=\textwidth]{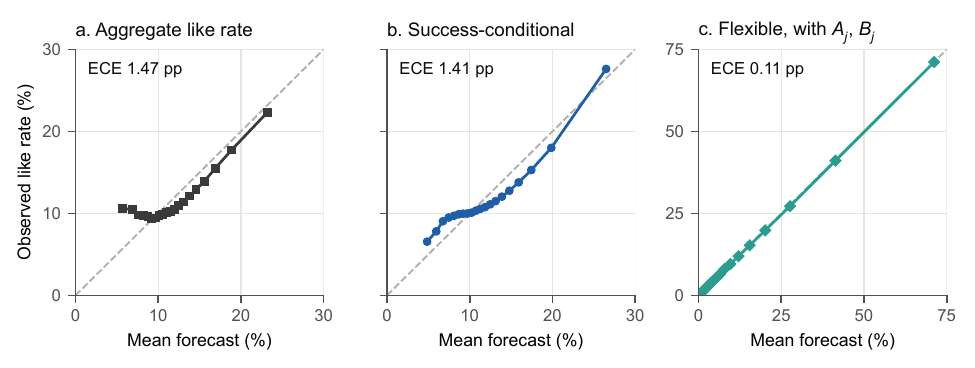}
\caption{Score-bin reliability on the evaluation plays of Section~\ref{sec:design}. Each point is one of twenty equal-count bins of the forecast: mean forecast against observed like rate. The dashed line marks perfect calibration. ECE: play-weighted mean absolute difference across bins.}
\label{fig:reliability}
\end{figure}

Figure~\ref{fig:reliability} assesses calibration in a different way, by bins of the forecast itself rather than by groups of viewers and levels. Both simple forecasts lie above the diagonal at the low end, where they forecast too few likes, and below it over most of the upper range, where they forecast too many. Their mean absolute gaps are \ECEAvg{} points for the aggregate and \ECECond{} for the success-conditional score. The flexible model spreads its forecasts far more widely, with bin means from \RelGbMin\% to \RelGbMax\%, and lies on the diagonal throughout (\ECEGbFull{} points). The two simple forecasts thus share a similar overall shape, and their difference lies in which viewers receive which forecast, which is what Table~\ref{tab:calib} shows.

\FloatBarrier

Table~\ref{tab:decomp} splits each forecast's error in each cell of Table~\ref{tab:calib} into the within-outcome residual, which the aggregate and the success-conditional score share, and the success term, in which they differ; each error is the sum of the two. Its first three columns compare the observed clear rate of each cell with the viewers' estimated chance of success $p_{kj}$ and with the levels' clear share $s_j$. The estimated chance tracks the observed clear rate closely in every cell, while the clear share does not, which is why the success-conditional score's success term is near zero throughout. The aggregate's success term is large and negative for the least able viewers on hard levels (\DecLowSuccAvg{} points) and large and positive for the most able (\DecHighSuccAvg{} points), and there the correction cuts the error sharply. The most able viewers on hard levels show how the parts add up. The aggregate's error of \DecHighErrAvg{} points is a residual of \DecHighRes{} plus a success term of \DecHighSuccAvg{}; the success-conditional score removes the success term (\DecHighSuccCond{}) but keeps the residual, for an error of \DecHighErrCond{} points. On easy levels and in the middle of the ability range, the success term is small, and the residual decides which forecast comes closer.

\begin{table}[!htbp]
\caption{Where the success-conditional correction helps: an accounting of forecast errors by cell}
\label{tab:decomp}
\centering
\tablesize
\setlength{\tabcolsep}{3.5pt}
\resizebox{\ifdim\width>\textwidth\textwidth\else\width\fi}{!}{%
\begin{tabular}{lrrrrrrrrr}
\toprule
& \multicolumn{3}{c}{Beat it (\%)} & Like & Within- & \multicolumn{2}{c}{Success term (pp)} & \multicolumn{2}{c}{Error (pp)} \\
\cmidrule(lr){2-4}\cmidrule(lr){7-8}\cmidrule(lr){9-10}
& Observed & $p_{kj}$ & $s_j$ & (\%) & outcome (pp) & Aggregate & Conditional & Aggregate & Conditional \\
\midrule
\multicolumn{10}{l}{\emph{Hardest three tenths}} \\
\quad Fifth 1 & 7.8 & 8.1 & 27.0 & 5.5 & $-$0.99 & $-$3.85 & $-$0.12 & $-$4.84 & $-$1.10 \\
\quad Fifth 2 & 13.4 & 13.6 & 25.6 & 6.9 & $-$0.77 & $-$2.65 & $-$0.15 & $-$3.43 & $-$0.92 \\
\quad Fifth 3 & 18.2 & 18.4 & 25.7 & 8.3 & $-$0.30 & $-$1.78 & $-$0.19 & $-$2.08 & $-$0.48 \\
\quad Fifth 4 & 22.8 & 23.3 & 26.0 & 10.2 & +0.62 & $-$0.87 & $-$0.22 & $-$0.25 & +0.40 \\
\quad Fifth 5 & 46.0 & 46.1 & 26.9 & 18.3 & +3.47 & +4.10 & $-$0.04 & +7.57 & +3.43 \\
\multicolumn{10}{l}{\emph{Middle four tenths}} \\
\quad Fifth 1 & 41.4 & 41.3 & 66.5 & 10.2 & +0.42 & $-$3.00 & +0.03 & $-$2.58 & +0.45 \\
\quad Fifth 2 & 59.0 & 59.2 & 66.5 & 11.1 & $-$0.66 & $-$0.98 & $-$0.04 & $-$1.65 & $-$0.70 \\
\quad Fifth 3 & 66.3 & 67.0 & 66.7 & 12.0 & $-$0.69 & $-$0.14 & $-$0.11 & $-$0.83 & $-$0.81 \\
\quad Fifth 4 & 72.9 & 73.4 & 66.9 & 11.8 & $-$1.52 & +0.64 & $-$0.09 & $-$0.88 & $-$1.61 \\
\quad Fifth 5 & 84.7 & 85.1 & 65.3 & 15.2 & +0.08 & +2.43 & $-$0.08 & +2.51 & 0.00 \\
\multicolumn{10}{l}{\emph{Easiest three tenths}} \\
\quad Fifth 1 & 76.0 & 76.0 & 89.2 & 12.9 & +1.45 & $-$1.15 & +0.03 & +0.30 & +1.47 \\
\quad Fifth 2 & 89.7 & 89.5 & 89.6 & 12.7 & +0.32 & +0.02 & +0.04 & +0.33 & +0.36 \\
\quad Fifth 3 & 92.5 & 92.5 & 89.6 & 11.5 & $-$1.11 & +0.24 & 0.00 & $-$0.87 & $-$1.11 \\
\quad Fifth 4 & 95.2 & 94.9 & 89.7 & 10.4 & $-$2.16 & +0.45 & +0.02 & $-$1.72 & $-$2.14 \\
\quad Fifth 5 & 97.6 & 97.5 & 89.4 & 11.6 & $-$1.26 & +0.69 & 0.00 & $-$0.58 & $-$1.27 \\
\bottomrule
\end{tabular}%
}
\par\vspace{4pt}
\begin{minipage}{\textwidth}\tablesize
\textit{Notes.} Evaluation plays of Section~\ref{sec:design}, by fifth of viewer ability and difficulty group. With $y$ the like, $C$ beating the level and $A_j$, $B_j$ the level's like rates among finishers and non-finishers, each forecast's error splits exactly into a within-outcome residual common to both, the mean of $C(y-A_j)+(1-C)(y-B_j)$, and a success term, the mean of $(C-s_j)(A_j-B_j)$ for the aggregate and $(C-p_{kj})(A_j-B_j)$ for the success-conditional score. Error: observed minus mean forecast. The success-conditional score has the smaller absolute error in 8 of 15 cells, holding 53\% of plays.
\end{minipage}
\end{table}

\FloatBarrier

Table~\ref{tab:port} examines that residual directly. In each cell it compares the like rate of held-out finishers with the mean finishers' like rate of past players on the same levels, and likewise for non-finishers. Most differences are within about two points, which is what the success-conditional score assumes. The largest exceptions are the most able finishers of hard levels, who like them more than past finishers did (\PortHardHighObs\% against \PortHardHighA\%). The least able non-finishers of easy levels likewise like them more than past non-finishers did (\PortEasyLowFailObs\% against \PortEasyLowB\%). Among finishers of hard levels, the like rate rises with ability, from \PortHardLowObs\% in the lowest fifth to \PortHardHighObs\% in the highest, while the rate of past finishers of the same levels rises only from \PortHardLowA\% to \PortHardHighA\%. A viewer's history thus carries information about their verdict beyond their chance of success. The flexible model can use that information and the success-conditional score cannot, which is why only the flexible model matches the observed like rate of the most able viewers on hard levels in Table~\ref{tab:calib}.

\begin{table}[!htbp]
\caption{Do outcome-specific like rates transfer to new viewers?}
\label{tab:port}
\centering
\tablesize
\begin{tabular}{lrrrrrr}
\toprule
& \multicolumn{3}{c}{Held-out finishers} & \multicolumn{3}{c}{Held-out non-finishers} \\
\cmidrule(lr){2-4}\cmidrule(lr){5-7}
& Plays & Like (\%) & Past $A_j$ (\%) & Plays & Like (\%) & Past $B_j$ (\%) \\
\midrule
\multicolumn{7}{l}{\emph{Hardest three tenths}} \\
\quad Fifth 1 & 31,065 & 22.7 & 22.5 & 366,951 & 4.1 & 5.2 \\
\quad Fifth 2 & 57,794 & 23.4 & 23.2 & 372,090 & 4.3 & 5.2 \\
\quad Fifth 3 & 39,101 & 25.3 & 23.7 & 175,343 & 4.6 & 5.3 \\
\quad Fifth 4 & 68,696 & 27.2 & 24.1 & 232,603 & 5.2 & 5.3 \\
\quad Fifth 5 & 299,872 & 32.9 & 26.0 & 352,083 & 5.8 & 5.3 \\
\multicolumn{7}{l}{\emph{Middle four tenths}} \\
\quad Fifth 1 & 231,720 & 16.4 & 16.4 & 327,831 & 5.9 & 5.2 \\
\quad Fifth 2 & 309,862 & 15.9 & 16.5 & 214,937 & 4.3 & 5.1 \\
\quad Fifth 3 & 185,435 & 16.0 & 16.6 & 94,427 & 4.2 & 5.1 \\
\quad Fifth 4 & 308,382 & 14.8 & 16.5 & 114,739 & 3.8 & 5.0 \\
\quad Fifth 5 & 660,657 & 17.4 & 17.0 & 119,301 & 3.1 & 5.0 \\
\multicolumn{7}{l}{\emph{Easiest three tenths}} \\
\quad Fifth 1 & 458,188 & 14.4 & 13.3 & 145,019 & 8.0 & 5.4 \\
\quad Fifth 2 & 512,780 & 13.5 & 13.2 & 58,701 & 5.3 & 5.2 \\
\quad Fifth 3 & 298,142 & 12.0 & 13.2 & 24,152 & 4.9 & 5.2 \\
\quad Fifth 4 & 503,181 & 10.7 & 13.0 & 25,579 & 4.6 & 5.2 \\
\quad Fifth 5 & 698,940 & 11.8 & 13.1 & 16,996 & 5.2 & 5.3 \\
\bottomrule
\end{tabular}
\par\vspace{4pt}
\begin{minipage}{\textwidth}\tablesize
\textit{Notes.} Evaluation plays of Section~\ref{sec:design}, by fifth of viewer ability and difficulty group. Like: observed like rate of held-out players with that outcome. Past $A_j$, $B_j$: the mean shrunk like rate of past finishers (non-finishers) of the same levels.
\end{minipage}
\end{table}

\FloatBarrier

Table~\ref{tab:splits} repeats the main comparisons on two further random splits of players and plays, each with refitted models. The results barely move. In every split, the success-conditional score lowers the aggregate's log loss by \SplitCondMin\% to \SplitCondMax\%, raises its within-player AUC by \SplitWCondMin{} to \SplitWCondMax{}, and lowers its calibration error from between \SplitCalAvgMin{} and \SplitCalAvgMax{} points to between \SplitCalCondMin{} and \SplitCalCondMax{} points. The outcome-separated rates lower the flexible model's log loss by \SplitGbMin\% to \SplitGbMax\% and raise its within-player AUC by \SplitWGbMin{} to \SplitWGbMax{}. The flexible models' calibration errors are already small and differ little between them.

\begin{table}[!htbp]
\caption{Stability of the forecasting results across random splits}
\label{tab:splits}
\centering
\tablesize
\setlength{\tabcolsep}{3.5pt}
\resizebox{\ifdim\width>\textwidth\textwidth\else\width\fi}{!}{%
\begin{tabular}{lrrrrrrrrr}
\toprule
& & \multicolumn{4}{c}{Success-conditional vs.\ aggregate} & \multicolumn{4}{c}{Flexible: with vs.\ without $A_j$, $B_j$} \\
\cmidrule(lr){3-6}\cmidrule(lr){7-10}
& Evaluation & Log loss & Within- & \multicolumn{2}{c}{Cal. error (pp)} & Log loss & Within- & \multicolumn{2}{c}{Cal. error (pp)} \\
\cmidrule(lr){5-6}\cmidrule(lr){9-10}
Split & plays & lower (\%) & AUC gain & Aggr. & Cond. & lower (\%) & AUC gain & Without & With \\
\midrule
Main split & 7,304,567 & 1.31 & 0.0092 & 2.15 & 1.14 & 0.21 & 0.0021 & 0.16 & 0.14 \\
Split 2 & 7,256,137 & 1.41 & 0.0095 & 2.31 & 1.29 & 0.20 & 0.0023 & 0.17 & 0.16 \\
Split 3 & 7,185,101 & 1.38 & 0.0090 & 2.05 & 1.03 & 0.23 & 0.0026 & 0.19 & 0.19 \\
\bottomrule
\end{tabular}%
}
\par\vspace{4pt}
\begin{minipage}{\textwidth}\tablesize
\textit{Notes.} Each split draws a new random division of every held-out player's plays into profile and targets and a new division of held-out players into fit and evaluation halves; the flexible models are refitted with a new seed.
\end{minipage}
\end{table}

\FloatBarrier

\end{document}